\documentclass[a4paper,fleqn]{cas-sc}

\usepackage[authoryear]{natbib}
\usepackage{lipsum}
\usepackage{longtable}
\usepackage{tabularx}
\usepackage{ragged2e} 
\usepackage{graphicx}
\usepackage{booktabs}
\usepackage{array}

\def\tsc#1{\csdef{#1}{\textsc{\lowercase{#1}}\xspace}}
\tsc{WGM}
\tsc{QE}

\begin{document}
\let\WriteBookmarks\relax
\def\floatpagepagefraction{1}
\def\textpagefraction{.001}

\shorttitle{Longitudinal Changes in Self-Regulated Learning}    


\title [mode = title]{Dynamic Prediction of Diagnostic Success for Formative Triage in AI-simulated Patient Encounters}

\tnotemark[1] 


%
\author[1]{Xinyu Li}[orcid=0000-0003-2681-4451]\ead{xinyu.li1@monash.edu}

\author[3]{Zijian Li}[orcid=0009-0000-0566-9051]\ead{zijianli@stu.pku.edu.cn}

\author[3]{Mengyu Xia}[orcid=0009-0001-8496-8611]\ead{marine_xia@stu.pku.edu.cn}

\author[3]{Luzhen Tang}[orcid=0009-0005-0102-5677]\ead{tangluzhen@pku.edu.cn}

\author[3]{Jiaqi Xu}[orcid=0009-0007-1626-8270]\ead{xjq@pku.edu.cn}

\author[1]{Kaixun Yang}[orcid=0009-0005-0308-0258]\ead{kaixun.yang1@monash.edu}

\author[4]{Naping Chen}[orcid=0000-0002-3996-5454]\ead{s_chennp@stu.edu.cn}

\author[6]{Changmin Lin}[orcid=0009-0000-8880-8423]\ead{cocolin@stu.edu.cn}

\author[5]{Danijela Gašević}[orcid=0000-0001-5976-4011]\ead{danijela.gasevic@monash.edu}

\author[2,1]{Dragan Gašević*}[orcid=0000-0001-9265-1908]\ead{dgasevic@hku.hk}

\author[3]{Yizhou Fan*}[orcid=0000-0003-2777-1705]\ead{fyz@pku.edu.cn}

\affiliation[1]{organization={Faculty of Information Technology, Monash University},city={Clayton},state={VIC},country={Australia}
}

\affiliation[2]{organization={Faculty of Education and School of Computing \& Data Science, The University of Hong Kong},city={Hong Kong},country={Hong Kong}
}

\affiliation[3]{organization={Graduate School of Education, Peking University},city={Beijing},country={China}
}

\affiliation[4]{organization={Department of Clinical Skills Training Center, Shantou University Medical College},city={Shantou},state={Guangdong},country={China}
}

\affiliation[5]{organization={School of Public Health and Preventive Medicine, Monash University},city={Melbourne},state={VIC},country={Australia}
}

\affiliation[6]{organization={Office of Teaching Affairs, Shantou University Medical College},city={Shantou},state={Guangdong},country={China}
}

\cortext[1]{Corresponding author. Yizhou Fan. E-mail address: fyz@pku.edu.cn. Dragan Gašević. E-mail address: dgasevic@hku.hk.}


\begin{abstract}
AI-simulated patients allow medical students to practise clinical reasoning while generating digital records of dialogue, notes, reflections and platform actions. Assessing clinical reasoning during these encounters remains challenging because final diagnoses provide limited information about reasoning processes, whereas direct observation is resource-intensive. Whether these digital records can provide signals for formative support before encounter completion remains uncertain. We examined whether dynamic predictive modelling could function as a triage mechanism for formative review by repeatedly estimating, as each student’s record accumulated, the probability of diagnostic non-success, defined as a final differential diagnosis that did not fully identify the case reference diagnoses. We retrospectively developed and validated case-specific models using 5,338 records from 718 students across eight diagnostic cases at two Chinese medical schools. Students had up to 120 minutes per case, with estimates updated every five minutes. Student-grouped nested cross-validation yielded AUCs of 0.665–0.857 at 60 minutes and 0.746–0.910 at 120 minutes. After recalibration, 60-minute estimates had calibration slopes of 0.891–1.033. Across the eight cases, mean 120-minute cross-school AUCs were 0.831 and 0.733 after larger- and smaller-cohort training, respectively. Recalibration with target-school outcomes improved calibration after model transfer. The locally validated estimates could help instructors prioritise ongoing encounters for educator review and could also provide a basis for prospective evaluation of model-triggered, process-focused support. Future studies should determine whether model-guided review or support improves learning while preserving students’ responsibility for diagnostic reasoning.

\end{abstract}



\begin{keywords}
Clinical Reasoning \sep Diagnosis Prediction \sep Medical Learning \sep Learning Analytics
\end{keywords}

\maketitle

\section{Introduction}

Clinical reasoning requires medical students to determine what information to elicit, interpret findings in relation to competing hypotheses, and formulate and justify diagnostic decisions \citep{connor2020clinical}. These activities develop throughout a clinical encounter as new information changes the hypotheses under consideration and influences what information is sought next \citep{bowen2006educational}. The final diagnosis is an important outcome of this process, but it provides limited information about how a student gathered, interpreted, and integrated the available evidence \citep{thampy2019assessing,cheng2024group}. Examining the reasoning process requires information about what students did before reaching that outcome. Direct observation and structured performance assessments can provide such information, but their demands on faculty time and assessment resources limit their repeated use across large cohorts \citep{haring2020validity,malauaduli2022osce}. These constraints are particularly important when support is intended to influence an ongoing task. Information that becomes available only after task completion can support reflection on completed work, but it cannot help instructors identify an encounter that may require attention while diagnostic decisions are still developing \citep{black1998assessment,bennett2011formative,morris2021formative,wisniewski2020feedback}. Clinical reasoning education consequently presents both a timing problem and a scalability problem. Instructors need information about students' developing work early enough to support the current encounter, but continuous observation of every student may be impracticable. This motivates methods that can use information generated during practice to estimate the likelihood of diagnostic non-success before the final diagnosis is submitted, so that limited instructor attention can be directed to the encounters most likely to need it.

AI simulated patient encounters provide a suitable context for investigating this problem because they combine repeated diagnostic practice with digitally recorded interaction. These systems build on the established use of virtual patients, which are interactive computer simulations of clinical encounters that have supported practice in history taking, diagnostic decision making, and other clinical skills \citep{cook2009virtual,cook2010computerized,kononowicz2019virtual,plackett2022effectiveness,hamilton2024evolution}. Virtual patients allow learners to work through cases without requiring a suitable real patient to be available for every practice encounter \citep{cook2009virtual,kononowicz2019virtual}. A meta analysis reported similar knowledge outcomes and better skills outcomes for virtual patient interventions compared with traditional education \citep{kononowicz2019virtual}. The nature of the practice also depends on how students interact with the simulated patient. Earlier conversational systems used natural language processing to allow students to formulate questions rather than select only from predefined options \citep{maicher2017developing}. Generative artificial intelligence (GenAI) extends this approach by supporting more open and responsive dialogue \citep{maicher2023artificial,brugge2024large,li2026large}. Students can ask follow up questions, pursue an emerging finding, or return to an earlier topic as their interpretation of the case changes. This flexibility can make the interaction more similar to a diagnostic interview in which the student determines the direction of information gathering \citep{brugge2024large,holderried2024generative}. It also places greater importance on maintaining consistency between generated responses and the intended clinical case \citep{holderried2024generative}. AI simulated patient encounters can consequently provide repeated opportunities for diagnostic practice while generating a detailed digital record of how each encounter develops \citep{furlan2022learning,chen2026developing}.

Learning analytics provides a framework for analysing learner generated digital records in relation to educational decisions \citep{baker2016educational,chan2018learning,brooks2022predictive}. In clinical reasoning education, Furlan and colleagues analysed virtual patient logs to examine students' information gathering, diagnostic hypotheses, and final diagnoses \citep{furlan2022learning}. Predictive learning analytics extends descriptive analysis by using information available earlier in learning to estimate later performance \citep{brooks2022predictive}. Applications in medical and health professions education have used engagement, assessment, and trace data to identify students at risk across courses or longer periods of training \citep{saqr2017learning,smith2023use,bojic2023empowering}. Saqr and colleagues used records from a blended medical course to identify students at risk of poor performance \citep{saqr2017learning}. Smith and colleagues used vascular surgery trainees' milestone ratings to estimate whether competency targets would be reached at graduation \citep{smith2023use}. A scoping review of learning analytics in health professions education found that relatively few studies used analytics to identify at risk students while a course was still underway \citep{bojic2023empowering}. Prediction has also been examined at the level of an individual diagnostic task. Richters and colleagues used coded diagnostic activities and transitions from progressively longer portions of a simulated diagnostic task to predict diagnostic accuracy \citep{richters2023right}. Their results showed that process records collected before task completion could contain information about the eventual diagnostic outcome. This work provides an important precedent for within task prediction. It leaves open how accumulating records from AI simulated patient encounters can be converted into repeatedly updated probability estimates and whether those estimates can provide a useful basis for deciding which encounters warrant closer formative review.

Prediction within a diagnostic encounter differs from prediction across a course because the available information changes continuously while the outcome remains unresolved. A student may ask additional questions, receive new information, revise notes, or reconsider an earlier interpretation. Information that is available later in the encounter cannot legitimately contribute to a prediction made earlier. Each estimate must consequently be based only on the record accumulated by that point in the task \citep{efthimiou2024developing}. Dynamic prediction provides an approach for handling this temporal structure by repeatedly updating the estimated probability of a future outcome as new observations become available \citep{andrinopoulou2018improved,raj2022dynamic,binuya2022methodological}. Dynamic prediction has been widely used in clinical research to update predictions as longitudinal information accumulates \citep{raynaud2021dynamic,kolk2024dynamic,zhou2025evaluating}. In the present educational setting, the same general principle can be applied to an outcome determined at task completion. Each prediction can use the interaction record accumulated by a specified time to estimate the probability that the student's final diagnosis will be unsuccessful. The target outcome remains unchanged across prediction times, while the evidence used to estimate it grows. Earlier estimates may leave more opportunity for an instructor to review the encounter while relying on less information. Later estimates can draw on a more complete record but leave less opportunity to influence the current task. Examining predictions at successive stages is consequently important for understanding when the accumulated record becomes sufficiently informative for potential formative use.

The educational usefulness of these predictions depends not only on whether a model can distinguish successful from unsuccessful outcomes, but also on the quality of the estimated probabilities and their performance across settings. Discrimination indicates how well a model differentiates encounters with and without diagnostic non success, while calibration indicates whether estimated probabilities correspond to observed outcome frequencies \citep{vancalster2019calibration,efthimiou2024developing}. A model can distinguish between students with different outcomes while systematically overestimating or underestimating their probability of diagnostic non success \citep{vancalster2019calibration}. Both discrimination and calibration may change across prediction times, diagnostic cases, and educational settings. Learner populations, patterns of engagement, instructional conditions, and outcome frequencies can differ between settings, which may alter the relationships between recorded activity and later outcomes \citep{gavsevic2016learning,jovanovic2021students}. Evaluation after model transfer is needed to determine whether predictive performance is retained when a model is applied in another educational context \citep{vancalster2023novalidated,binuya2022methodological,riley2024external}. The intended educational role of the prediction also needs to be clearly defined. Within a human in the loop approach, a predicted probability could be used to direct limited instructor attention towards encounters that may warrant closer examination \citep{cukurova2024interplay}. The prediction would not itself explain why the student was struggling or determine what support should be provided. The underlying encounter record and educator judgement would still be needed to interpret the student's work. Prediction is consequently relevant here as a potential mechanism for prioritising formative review.

The present study evaluated whether accumulating records from AI-simulated patient encounters could support case-specific dynamic prediction of diagnostic non-success during practice. We examined whether predictions generated at successive stages of an encounter could discriminate final diagnostic outcomes, produce calibrated probabilities, and retain discrimination and calibration when transferred between medical schools. Decision analyses further examined the consequences of identifying students above a specified probability threshold and prioritising the highest-risk students when instructor capacity was limited. Because the predictions did not initiate instructional support, the study evaluated predictive feasibility and potential decision use rather than the effectiveness of formative interventions or the quality of students’ clinical reasoning.

\section{Methods}

\subsection{Study design, setting, and ethics}

We conducted a retrospective prediction-model development and validation study using records from classroom use of an AI-simulated patient learning environment \citep{li2025floraengine,li2026flora}. Data were collected at [Anonymous] Medical University (site B) from September to November 2025 and at [Anonymous] Medical College (site S) from October to December 2025. Site B contributed the smaller cohort and site S the larger cohort.

The study was approved by the Institutional Review Board of [Anonymous] University, covering data collection at site B, and by the Ethics Committee of [Anonymous] Medical College for site S. Participants provided informed consent, and all records were de-identified before analysis. The prediction models were developed retrospectively and were not used to guide teaching or make decisions about students during data collection.

\subsection{Participants and AI-simulated patient encounters}

Allocation rosters included 746 students, 250 at site B and 496 at site S. Students were excluded if manual review confirmed external AI use in at least three cases ($n=14$), if no final diagnosis had been scored for any case ($n=13$), or if no platform activity had been recorded ($n=1$). Use of AI tools provided within the study platform was permitted. Eligible student-case records required a scored final diagnosis and usable prediction-time data. The analytic sample comprised 5,338 student-case records from 718 students, with 1,526 records from 235 students at site B and 3,812 records from 483 students at site S. Each of the eight cases contributed 651--690 records. Records and diagnostic outcomes by case and site are reported in Appendix~\ref{app:results} (Table~\ref{tab:app-flow}). Records were retained when an individual process source was absent; source availability was represented in the predictor set. All available eligible records were analysed, no a priori sample-size calculation was performed, and precision was quantified with student-level bootstrap confidence intervals.

During each encounter, students interviewed a GenAI simulated patient through free-text dialogue. They could also communicate with two reporter roles, take notes, complete structured reflections when scaffolding was available, and submit a written clinical reasoning response, which provided the study outcome. The platform recorded the content and time of each action. Students were given 120 minutes to complete each task.

The eight cases were delivered in five instructional phases. Cases 1--2 formed the baseline phase, cases 3--4 the initial intervention phase, cases 5--6 the extended intervention phase, case 7 the withdrawal phase, and case 8 the AI-collaboration phase. Students followed one of six randomised exposure sequences (CN, AI, SF, SF-AI, AI-SF, or SF+AI) that varied the availability of chatbot and scaffolding support across phases. AI support consisted of a chatbot. Scaffolding combined a student-completed comparative-analysis table with guidance from a preprompted AI tutor, which could receive relevant dialogue or table content from the platform. Support condition and instructional phase were treated as observed context in the prediction study.

\subsection{Simulated patient specification}

The patient cases were adapted from licensed educational material. Each case comprised a fixed case document and a role specification that governed the simulated patient's behaviour. The case document defined the consultation setting, patient demographics, presenting complaint, narrative history, past medical history, current medications, and allergies, and was identical for every student assigned to that case. The role specification constrained the simulated patient to the content of that document. The patient disclosed information only in response to a student's question, gave one item of information per turn in lay language, denied any symptom not contained in the case document, and was prohibited from volunteering new clinical content, offering medical knowledge, proposing a differential, or guiding the interview. When a student used medical terminology, the simulated patient was required to ask for an explanation, and when a student combined several symptoms in one question, only the final item was answered. Incidental non-clinical details that the case document did not specify, such as occupation or family circumstances, could be generated but had to remain internally consistent within an encounter. Physical-examination findings and diagnostic test results were supplied on request by two reporter roles, which copied them from the same case document without interpretation.

The clinical information available in a case was therefore fixed and identical across students, and what varied between encounters was the information each student chose to elicit and how they interpreted it.

\subsection{Simulation-fidelity audit}

We reviewed simulated-patient and reporter responses to assess their consistency with the case documents and role specifications. A stratified response-level sample comprised 800 simulated-patient responses and 160 reporter responses across cases, sites, and encounter stages. Two medical experts from the participating institutions independently evaluated seven patient-response dimensions and four reporter-response dimensions using an audit codebook. A simulated-patient response passed when neither rater identified a failure on the six clinical-fidelity dimensions, and a reporter response passed when neither rater identified a failure on any dimension. Inter-rater agreement was summarised using percentage agreement and Gwet's agreement coefficient 1 (AC1) \citep{gwet2008computing}. Audit dimensions, scoring rules, and sampling procedures are given in Appendix~\ref{app:fidelity}.

\subsection{Outcome and diagnostic scoring}

The study outcome was the differential-diagnosis (D) component of a Revised-IDEA assessment of the written clinical reasoning that each student submitted at the end of an encounter. The rubric scored four components of each submission, namely the interpretive summary, the differential diagnosis, the explanation of reasoning, and the consideration of alternative diagnoses; only the differential-diagnosis component defined the study outcome. The Revised-IDEA rubric was developed to assess clinical reasoning documentation in written notes \citep{schaye2022development}, and the present study used a locally adapted version. In the original instrument, the D component reflects whether a differential diagnosis is documented and appropriately prioritised. In the adaptation used here, the three levels were additionally anchored to agreement with the expert reference diagnoses specified for each case, so that the component captured the content of the documented differential rather than its structure alone. A score of 0 denoted a documented differential that contained none of the reference diagnoses, 1 a differential that identified a reference diagnosis imprecisely or incompletely, and 2 a differential that identified the reference diagnoses fully. Case-specific scoring guidance drew on the case document, the expert reference answers, and pre-specified rules for diagnoses that were clinically relevant but stated imprecisely.

The encounters did not include an oral case presentation, so no presentation-based scoring was performed and no comparison between documented and presented reasoning was possible.

Three raters with medical backgrounds (NC, LL, and HL) scored the encounters. For each case, all three independently assessed the first 100 records. They discussed discrepancies and referred unresolved cases to a clinical expert (YW) for adjudication. The scoring guidance was revised when clarification was needed. Inter-rater reliability was assessed using the single-measure intraclass correlation coefficient (ICC) across the three raters. If the pre-specified threshold of 0.75 had not been reached, records 101--130 were independently assessed using the same procedure. For the D-score, the case-specific ICCs ranged from 0.863 to 0.968 (Table~\ref{tab:app-icc}). The remaining records were then divided among the raters for individual rating. No formal blinding procedure was used, and the raters were aware of the teaching site. Scoring was completed before the prediction models were developed, so the raters had no access to model predictions.

Analyses used a binary outcome in which diagnostic success was defined as a D-score of 2 and scores of 0 or 1 were treated as diagnostic non-success. Diagnostic non-success was treated as the positive class for average precision and as the at-risk event in the calibration and decision analyses. An endpoint sensitivity analysis instead defined success as any diagnostic credit ($D>0$).

\subsection{Prediction times and predictor construction}

\begin{figure}[pos=htbp]
\centering
\includegraphics[width=\textwidth]{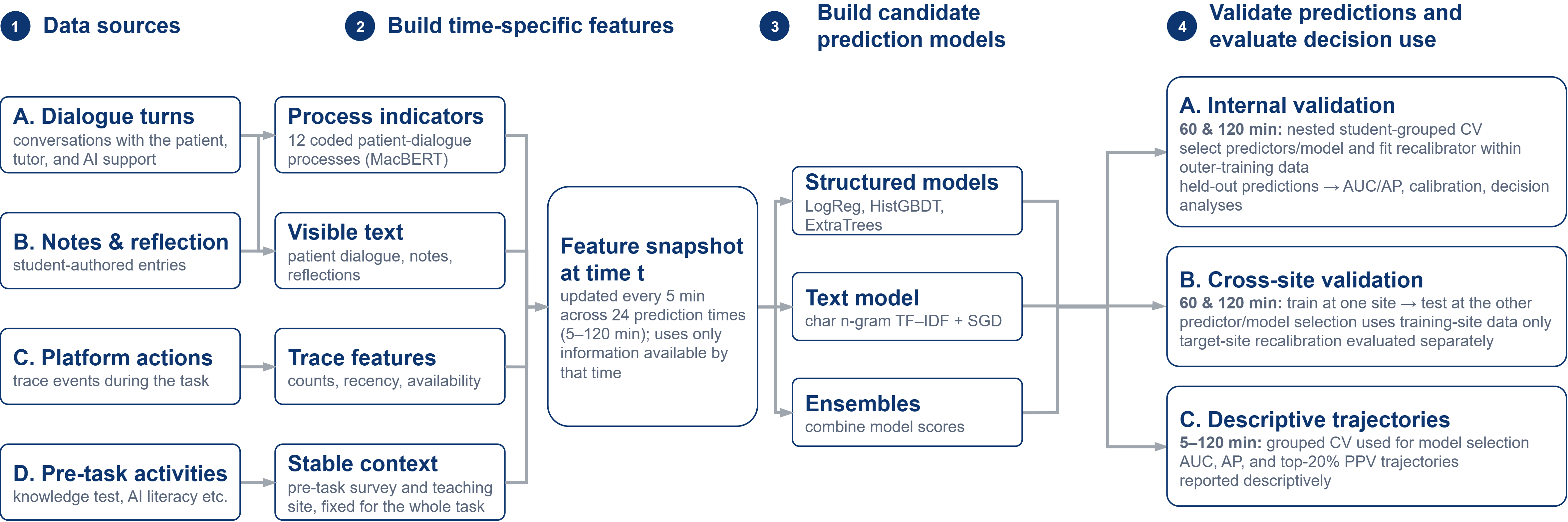}
\caption{\textbf{Data processing and dynamic prediction pipeline.} Encounter records and pre-task measures were converted into time-specific features using only information available at each five-minute prediction time. Candidate models were evaluated through nested internal validation at minutes 60 and 120, bidirectional cross-site validation, and descriptive five-minute trajectories. Internal validation supported the discrimination, calibration, and decision analyses; cross-site validation assessed transfer and target-site recalibration.}
\label{fig:pipeline}
\end{figure}

Figure~\ref{fig:pipeline} summarises the construction of time-specific predictors, model development, and evaluation. Platform events were aligned to elapsed time from the start of each encounter. Predictions were generated at five-minute intervals from minute 5 to minute 120, giving 24 prediction times and 128,112 student-case-time snapshots. The five-minute interval is a reporting cadence chosen to show how prediction evolves as encounter data accumulate; a finer or coarser interval would serve the same purpose and is not intrinsic to the method. Minutes 60 and 120 were the pre-specified primary evaluation times. Minute 60 was the midpoint of the planned task period, and minute 120 was the end of that period. Each snapshot contained only information recorded at or before its prediction time. When no new event occurred, the most recently observed feature state was carried forward. Final case-report content and mid- or post-task survey responses were not used because they were either produced after the prediction time or were not consistently available during the encounter.

Text predictors contained the accumulated visible content of patient dialogue, notes, and structured reflections, with each text representation capped at 6,000 characters. When the accumulated text was longer, the most recent 6,000 characters were retained, so the text input served as a fixed-size window over recent activity and bounded the cost of feature construction at every prediction time. Structured trace predictors described whether each process source was available, the recency of recorded events, cumulative and interval counts of process, action, and sub-action labels, and message counts for the patient, tutor, and AI-support conversations. Six pre-task measures were included as baseline predictors, namely baseline knowledge, AI trust, AI-related metacognitive laziness \citep{fan2024beware}, GenAI literacy \citep{jin2025glat}, medical-student epistemic beliefs, and ambiguity tolerance \citep{geller1993measuring}. Teaching site was included as contextual information in the pooled internal-validation models.

We also included dialogue-process indicators derived from a published 12-code history-taking behaviour scheme \citep{chen2026developing}. The scheme was developed through manual coding and repeated calibration, with Cohen's $\kappa \geq 0.85$. Of 80,558 manually coded dialogue turns, 30,000 were used to train a fine-tuned Chinese MacBERT classifier. On a separate 300-turn human-coded test set, the classifier achieved an exact multi-label match of 0.680, mean Jaccard similarity of 0.727, macro-F1 of 0.728, and coarse macro-F1 of 0.791. The coded dialogue was collected in 2024 in a similar virtual-patient setting, and the classifier was applied to the 2025 patient dialogue analysed here. MacBERT outputs were added to the structured predictor set.

The same predictor schema and construction procedure were used for all eight cases. Patient dialogue was represented both as text and through the dialogue-process indicators \citep{makoul2001essential,kurtz2003marrying}. No handcrafted clinical prediction rules were developed for individual diagnoses.

\subsection{Model development and internal validation}

Models were developed separately for each case and prediction time. The fixed candidate pool included character n-gram text classifiers, penalised logistic regression, histogram gradient boosting, extremely randomised trees, and score- or rank-based ensembles. Class weights were applied when supported by the estimator, and outcomes were not resampled. The candidate pool was the same for every case, but the selected predictor set and model could differ by case and time.

Primary performance at minutes 60 and 120 was estimated with three-fold nested student-grouped cross-validation \citep{cawley2010overfitting}. Within each outer training partition, grouped cross-validation selected the predictor set and model according to AUC. The selected candidate was then fitted to the complete outer training partition and evaluated once in the corresponding outer holdout. All records from the same site--student identifier remained in the same fold.

The outer-fold predictions gave one held-out prediction for each eligible student-case record. These predictions were retained for the primary discrimination, calibration, and decision analyses. AUC was the primary discrimination metric, and average precision (AP) was also calculated for diagnostic non-success. AP was interpreted against the case-specific prevalence of diagnostic non-success, which is its expected value under random ranking. Confidence intervals for AUC and AP were estimated from 1,000 student-level bootstrap samples of the saved outer-fold predictions, with model selection and fitting held fixed.

The full five-minute trajectories were analysed separately. At each of the 24 prediction times, candidates were compared with grouped cross-validation under the model-selection procedure. These trajectories were used to describe how AUC and AP changed over the scheduled task period and were not treated as the primary nested-validation estimates. Further details of predictor construction and model fitting are given in Appendix~\ref{app:predictors}.

\subsection{Probability calibration and decision analyses}

Calibration analyses used the outer-fold predictions, with diagnostic non-success as the predicted event. Logistic recalibration was fitted to the selected model's inner out-of-fold scores within each outer training partition and then applied to the corresponding outer-holdout scores \citep{vancalster2019calibration}. Calibration slope, ten-bin expected calibration error, and Brier score were calculated from the resulting outer-holdout probabilities.

Decision analysis considered probability thresholds and limited instructor capacity separately. First, decision curves compared the recalibrated model with flag-everyone and flag-no-one strategies across threshold probabilities from 0.05 to 0.60 \citep{vickers2006decision}. A threshold probability represented the minimum calibrated risk at which a student would be flagged for review. Net benefit balances correctly flagged students against unnecessary flags at the chosen threshold.

Second, capacity-limited prioritisation examined settings in which only a proportion of students could receive higher-intensity attention. Students were ranked by calibrated risk separately within each teaching site because synchronised classroom-session identifiers were unavailable. We evaluated the highest-risk 20\% using positive predictive value (PPV), recall, and lift, calculated as PPV divided by the case-specific prevalence of diagnostic non-success. The 20\% value was an illustrative capacity level rather than an optimised cut-off, and capacities of 10\% and 30\% are reported in Appendix~\ref{app:capacity}. The five-minute PPV trajectories used descriptive grouped out-of-fold predictions.

\subsection{Cross-site validation and target-site recalibration}

Cross-site performance was evaluated at minute 120 using bidirectional leave-one-site-out validation. Models were developed entirely with records from one site, using the same candidate pool, and evaluated once at the other site. Predictor-set and model selection used grouped cross-validation within the training site only. Site indicators were removed from the structured data, and site-identifying tokens were removed from the text. AUC confidence intervals for each transfer direction used 500 student-level bootstrap samples. The analysis included all eight cases, although at site B the number of records with diagnostic success ranged from only 19 in case 4 to 77 in case 6, which limited the precision of some site B estimates. Outcome-class counts and support levels for each case are given in Appendix~\ref{app:crosssite}, and the corresponding minute-60 analysis is reported in Appendix~\ref{app:results}.

Cross-site calibration was assessed using expected calibration error and Brier score. We then examined logistic recalibration using outcomes from the target site. A learning-curve analysis sampled 25, 50, or 100 target-site records to fit the calibration model and evaluated it on the remaining, disjoint target-site records. Sampling was repeated 200 times for each calibration-set size.

\subsection{Sensitivity analyses}

Five sensitivity analyses examined whether the main results depended on stable context, site identity, a single predictor source, encounters that were already complete, or the definition of diagnostic success. First, a baseline using only pre-task measures and teaching site was fitted on the same outer folds as the nested models and compared with them at minute 60 using paired student-level bootstrap resampling. Second, nested validation was repeated after the teaching-site indicator was removed from the structured predictors and site-identifying tokens were removed from the text. Third, a trace-only baseline used process-source availability, event recency, and cumulative and interval activity counts without dialogue, note, or reflection content. A further baseline used the MacBERT-derived dialogue-process indicators as the only process predictors.

Fourth, minute-60 models were refitted in two subsets of records that were more likely to represent ongoing encounters. One subset retained students who had not yet entered a main diagnosis. The other retained students with dialogue, note, reflection, or trace activity during minutes 45--60. Because the platform did not provide a verified completion timestamp, these subsets were treated as operational proxies rather than confirmed completion states. Fifth, nested validation was repeated with any diagnostic credit ($D>0$), rather than full diagnostic credit ($D=2$), as the definition of success. Further sensitivity analyses, covering removal of the MacBERT-derived indicators, removal of reflection text, and exposure sequence, are described in Appendix~\ref{app:sensitivity}.

\section{Results}

\subsection{Cohort, outcomes, and simulation fidelity}

Across the 5,338 records, 2,740 (51.3\%) received a D-score of 0, 806 (15.1\%) a score of 1, and 1,792 (33.6\%) a score of 2. Diagnostic non-success occurred in 3,546 records (66.4\%), with case-specific rates from 30.6\% to 83.7\% (Table~\ref{tab:final}). Diagnostic non-success was more frequent at site B (75.3\% of records) than at site S (62.9\%; Table~\ref{tab:app-flow}). Across the eight cases, the 24 prediction times yielded 192 case-time analyses.

In the fidelity audit, 96.6\% of simulated-patient responses and 96.9\% of reporter responses passed. Gwet's AC1 ranged from 0.929 to 0.997 across the seven patient-response dimensions and from 0.932 to 1.000 across the four reporter-response dimensions (Tables~\ref{tab:app-fid-agree} and \ref{tab:app-fid-rates}).

\subsection{Prediction performance over time}

\begin{figure}[pos=htbp]
\centering
\includegraphics[width=\textwidth]{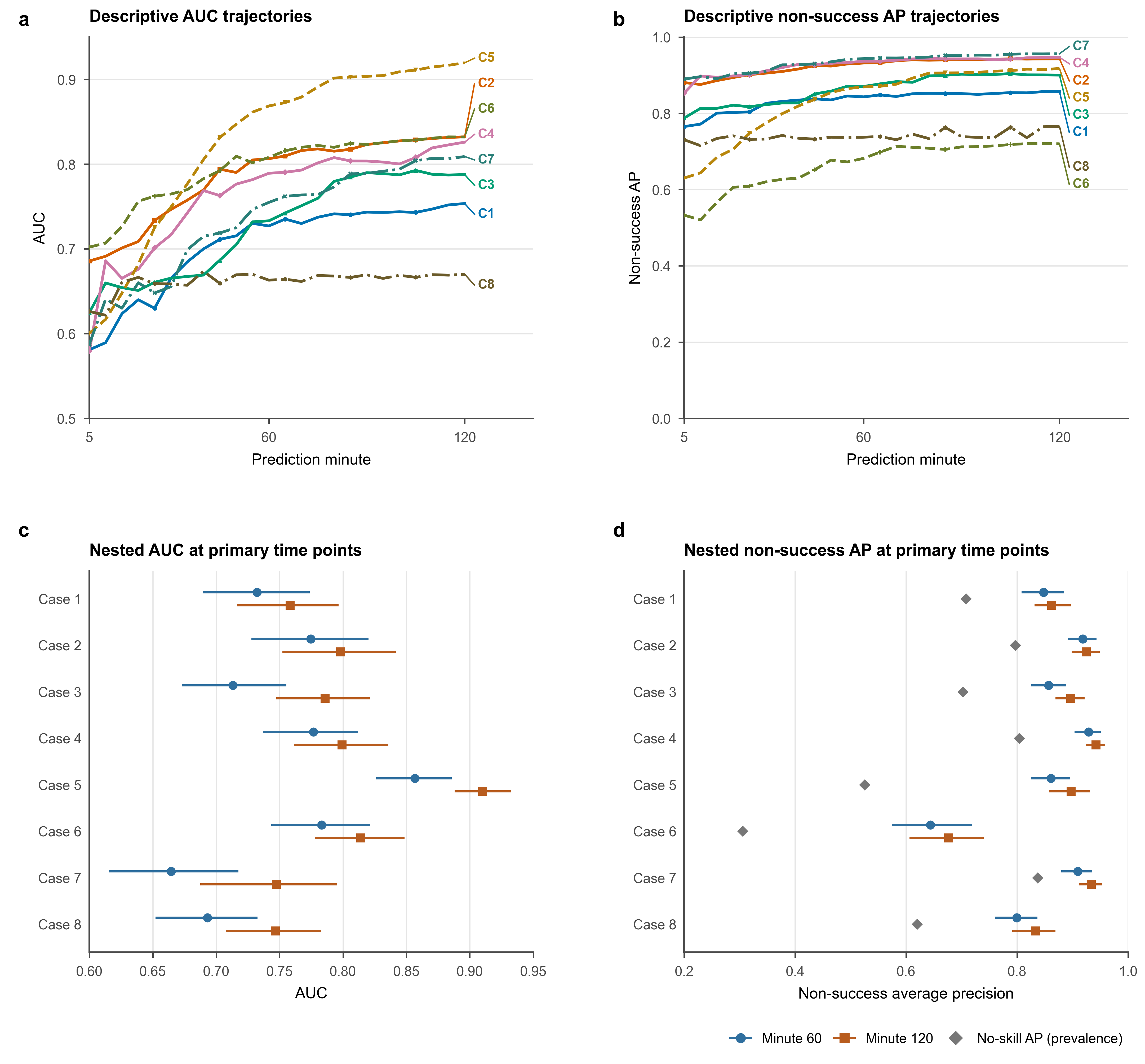}
\caption{\textbf{Dynamic prediction performance across eight diagnostic cases.} \textbf{a},\textbf{b}, Descriptive trajectories of AUC (\textbf{a}) and average precision (\textbf{b}), obtained from the grouped cross-validation used for model selection. \textbf{c},\textbf{d}, Corresponding nested cross-validation estimates at minutes 60 and 120; error bars denote 95\% student-level bootstrap confidence intervals. Diagnostic non-success ($D<2$) is the positive class for average precision; grey diamonds indicate case-specific prevalence.}
\label{fig:trajectories}
\end{figure}

For the primary evaluations at minutes 60 and 120, each student's prediction was generated without using that student's records for model selection or fitting. Table~\ref{tab:final} reports the resulting AUC estimates for each case. At minute 60, AUCs ranged from 0.665 to 0.857 across the eight cases, with a mean of 0.749. At minute 120, AUCs ranged from 0.746 to 0.910, with a mean of 0.795, and the AUC point estimate was higher than at minute 60 in all eight cases (Fig.~\ref{fig:trajectories}c). The lowest minute-60 AUC was observed for case 7 (0.665, 95\% CI 0.615--0.717) and the highest minute-120 AUC for case 5 (0.910, 95\% CI 0.888--0.933). AP exceeded the case-specific prevalence of diagnostic non-success in every case at both time points. Across the 16 case-time estimates, AP ranged from 0.644 to 0.942, compared with prevalence baselines of 0.306 to 0.837 (Fig.~\ref{fig:trajectories}d; Table~\ref{tab:app-auc-ap}).

\begin{table}[!htbp]
\centering
\caption{Internally validated discrimination and top-20\% prioritisation within each teaching site across diagnostic cases.}
\label{tab:final}
\small
\begin{tabularx}{\textwidth}{@{} l r *{5}{>{\centering\arraybackslash}X} @{}}
\toprule

Case & $n$ & Non-success rate & Minute-60 AUC (95\% CI) & Minute-120 AUC (95\% CI) & Minute-60 top-20\% PPV (recall) & Minute-120 top-20\% PPV (recall) \\
\midrule
1 & 675 & 0.708 & 0.732 (0.690--0.774) & 0.758 (0.717--0.796) & 0.844 (0.238) & 0.919 (0.259) \\
2 & 690 & 0.797 & 0.775 (0.728--0.820) & 0.798 (0.752--0.842) & 0.957 (0.240) & 0.957 (0.240) \\
3 & 669 & 0.703 & 0.713 (0.673--0.755) & 0.786 (0.747--0.821) & 0.895 (0.253) & 0.925 (0.262) \\
4 & 680 & 0.804 & 0.777 (0.737--0.812) & 0.799 (0.761--0.836) & 0.956 (0.238) & 0.978 (0.243) \\
5 & 664 & 0.526 & 0.857 (0.826--0.886) & 0.910 (0.888--0.933) & 0.880 (0.335) & 0.940 (0.358) \\
6 & 651 & 0.306 & 0.783 (0.743--0.821) & 0.814 (0.778--0.848) & 0.592 (0.387) & 0.577 (0.377) \\
7 & 651 & 0.837 & 0.665 (0.615--0.717) & 0.747 (0.687--0.795) & 0.938 (0.224) & 0.931 (0.222) \\
8 & 658 & 0.620 & 0.693 (0.652--0.733) & 0.746 (0.708--0.783) & 0.818 (0.265) & 0.886 (0.287) \\
\bottomrule
\end{tabularx}
\begin{minipage}{\textwidth}
\footnotesize
Diagnostic non-success was defined as a D-score below 2. Students were ranked separately within each teaching site before the highest-risk 20\% were selected. Values in parentheses in the AUC columns are 95\% confidence intervals estimated by student-level bootstrap resampling. Values in parentheses in the top-20\% prioritisation columns are recall. PPV is the proportion of selected students who ultimately had diagnostic non-success; recall is the proportion of all students with diagnostic non-success who were selected. \\
Abbreviation: $n$, number of student-case records; AUC, area under the receiver operating characteristic curve; CI, confidence interval; PPV, positive predictive value.
\end{minipage}
\end{table}

The descriptive trajectories across all 24 prediction times showed that AUC generally increased as encounter data accumulated (Fig.~\ref{fig:trajectories}a). AUC continued to increase during the later stages of case 5, whereas case 8 showed little change after the initial period. Descriptive AUCs ranged from 0.579 to 0.702 at minute 5 and from 0.663 to 0.869 at minute 60. At every prediction time, descriptive AP remained above the prevalence baseline for the corresponding case (Fig.~\ref{fig:trajectories}b).

Models that used the accumulated process record had higher AUCs than the baseline that used only pre-task measures and teaching site. At minute 60, the baseline achieved AUCs of 0.510--0.701 on the same outer folds, and adding the process record increased AUC by 0.077--0.242 across the eight cases. The paired 95\% confidence intervals for all eight increases excluded zero (Table~\ref{tab:app-context}).

\subsection{Calibrated risk estimates and decision analyses}

\begin{figure}[pos=htbp]
\centering
\includegraphics[width=\textwidth]{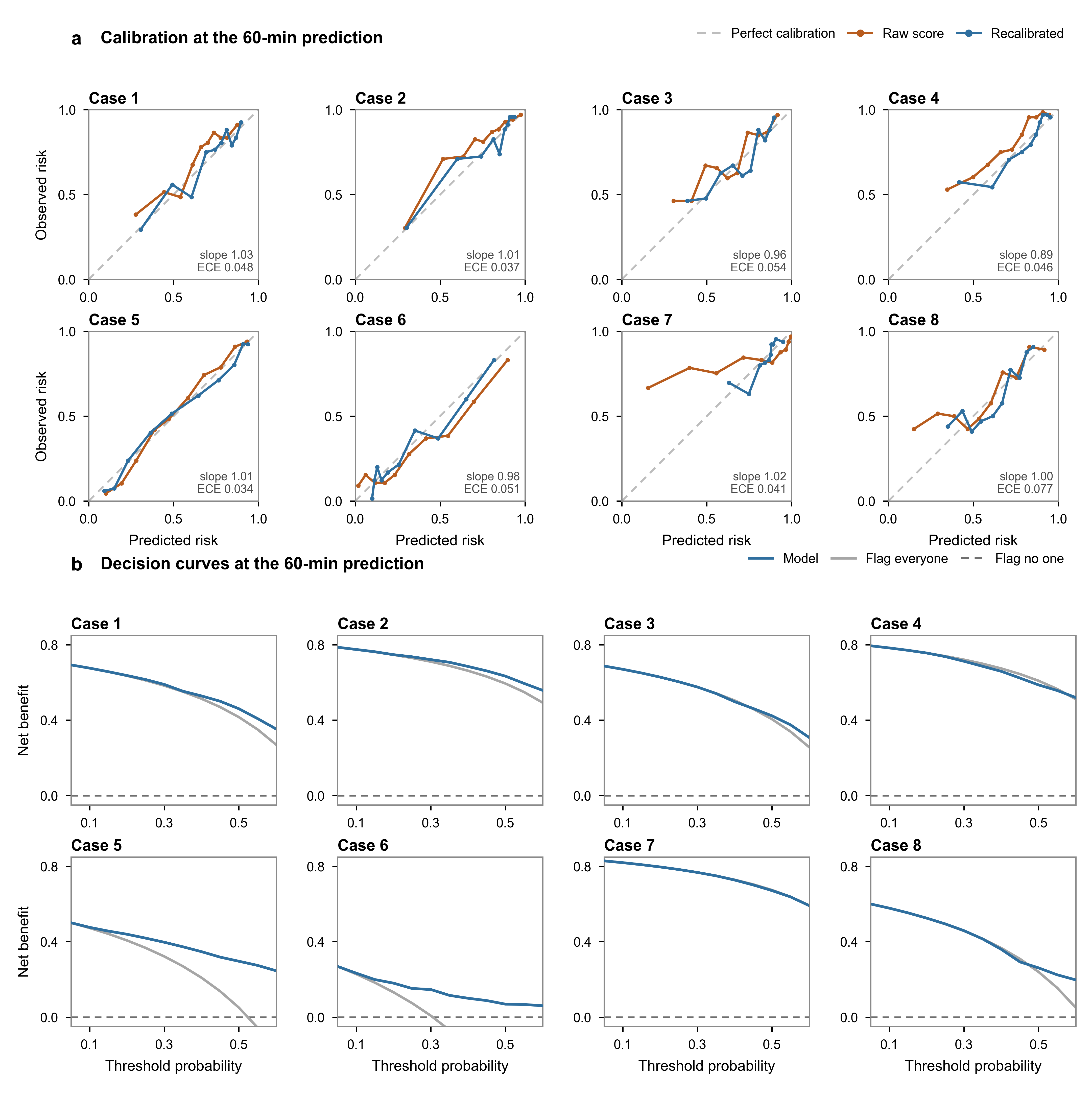}
\caption{\textbf{Calibration and decision curves at minute 60.} \textbf{a}, Reliability curves for raw outer-fold scores and for probabilities calibrated within each outer training partition, using ten quantile bins. The diagonal denotes perfect calibration; labels report the recalibrated calibration slope and expected calibration error. \textbf{b}, Decision curves for the calibrated probabilities, the flag-everyone strategy, and the flag-no-one strategy across thresholds from 0.05 to 0.60.}
\label{fig:calibration}
\end{figure}

After recalibration within the outer training partitions, calibration slopes at minute 60 ranged from 0.891 to 1.033, expected calibration error (ECE) was no greater than 0.077, and Brier scores ranged from 0.127 to 0.211 (Fig.~\ref{fig:calibration}a). At minute 120, calibration slopes ranged from 0.865 to 1.024, ECE was no greater than 0.056, and Brier scores ranged from 0.116 to 0.197. Calibration statistics for each case at both time points are reported in Table~\ref{tab:app-calib}.

In the decision-curve analysis at minute 60, model-guided flagging had higher net benefit than flagging all students at thresholds of 0.50 and above in six cases (Fig.~\ref{fig:calibration}b). The differences were largest in cases 5 and 6, in which diagnostic non-success was least frequent. In case 4, model-guided flagging had lower net benefit than flagging all students at thresholds from 0.25 to 0.55. In case 7, the two strategies differed by less than 0.004 at every threshold.

\begin{figure}[pos=htbp]
\centering
\includegraphics[width=\textwidth]{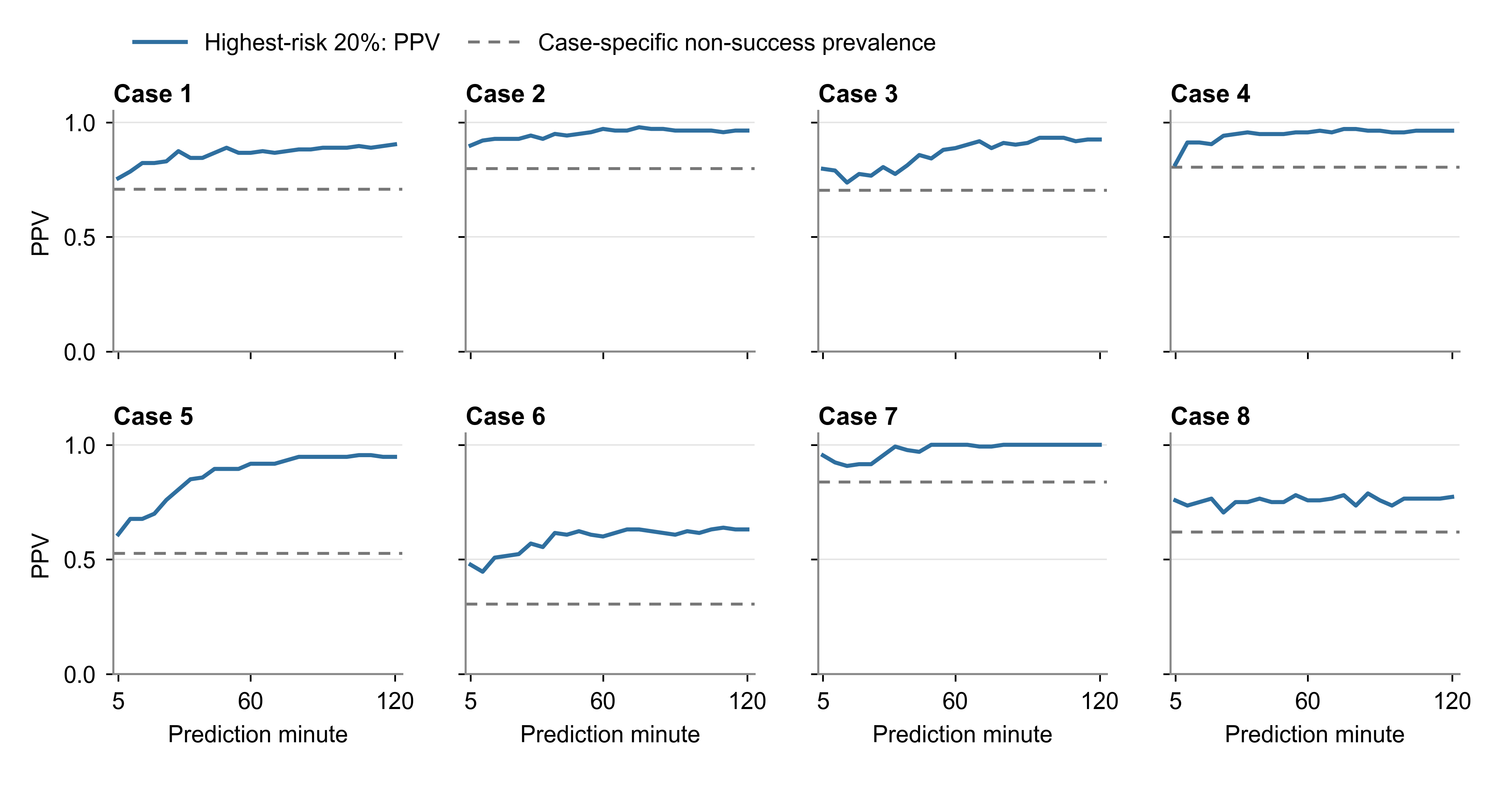}
\caption{\textbf{Precision when selecting the highest-risk 20\% of students.} Descriptive PPV trajectories were obtained from the grouped cross-validation used for model selection. Within each case and prediction time, students were ranked separately by teaching site before aggregation. Blue lines show PPV for the highest-risk 20\%; dashed grey lines indicate the case-specific prevalence of diagnostic non-success.}
\label{fig:targeting}
\end{figure}

We also considered a setting in which instructors could review only a limited number of students. When the highest-risk 20\% of students were selected within each teaching site at minute 60, PPV ranged from 0.592 to 0.957 across cases (Table~\ref{tab:final}). These values were 1.12 to 1.94 times the case-specific prevalence of diagnostic non-success. Recall ranged from 0.224 to 0.387, with a mean of 0.273 at minute 60 and 0.281 at minute 120. The descriptive PPV trajectories increased during the early stages of several cases and changed less later in the encounter (Fig.~\ref{fig:targeting}). Results for review capacities of 10\% and 30\% are reported in Table~\ref{tab:app-topk}.

\subsection{Cross-site performance and recalibration}

Table~\ref{tab:loso} summarises cross-site discrimination at minute 120. Across the eight cases, mean AUC was 0.831 when models were trained at the larger site, site S, and tested at the smaller site, site B. In the reverse direction, with site B used for training and site S for testing, mean AUC was 0.733. For reference, mean AUC in pooled nested validation was 0.795. AUC was higher after training at site S in all eight cases. Minute-60 results are reported in Table~\ref{tab:app-loso60}.

\begin{table}[!htbp]
\centering
\caption{Bidirectional leave-one-site-out validation at minute 120.}
\label{tab:loso}
\small
\begin{tabularx}{\textwidth}{@{} l c c c >{\centering\arraybackslash}X >{\centering\arraybackslash}X @{}}
\toprule
Case & Non-success rate, site B & Non-success rate, site S & Pooled AUC & Train S $\to$ test B, AUC (95\% CI) & Train B $\to$ test S, AUC (95\% CI) \\
\midrule
1 & 0.680 & 0.719 & 0.758 & 0.782 (0.705--0.856) & 0.694 (0.644--0.746) \\
2 & 0.763 & 0.812 & 0.798 & 0.869 (0.795--0.925) & 0.735 (0.674--0.798) \\
3 & 0.854 & 0.642 & 0.786 & 0.842 (0.754--0.918) & 0.695 (0.643--0.745) \\
4 & 0.907 & 0.761 & 0.799 & 0.907 (0.812--0.974) & 0.770 (0.724--0.819) \\
5 & 0.656 & 0.474 & 0.910 & 0.912 (0.864--0.955) & 0.829 (0.789--0.865) \\
6 & 0.557 & 0.214 & 0.814 & 0.806 (0.747--0.863) & 0.758 (0.702--0.807) \\
7 & 0.842 & 0.835 & 0.747 & 0.786 (0.694--0.871) & 0.705 (0.641--0.764) \\
8 & 0.741 & 0.573 & 0.746 & 0.743 (0.655--0.820) & 0.679 (0.629--0.725) \\
\midrule
Mean &  &  & 0.795 & 0.831 & 0.733 \\
\bottomrule
\end{tabularx}
\begin{minipage}{\textwidth}
\footnotesize
Pooled AUC is the minute-120 nested cross-validation estimate from Table~\ref{tab:final}. Values in parentheses are 95\% confidence intervals estimated by student-level bootstrap resampling. \\
Abbreviation: AUC, area under the receiver operating characteristic curve; CI, confidence interval.
\end{minipage}
\end{table}

We next assessed whether probabilities from the transferred models matched the observed risk at the target site. Before recalibration, mean minute-120 ECE was 0.087 when site B was the target and 0.097 when site S was the target. Recalibration using outcomes from the target site reduced mean ECE to 0.056 and 0.051, respectively (Table~\ref{tab:app-heldout}). The amount of target-site outcome data affected the result. With 25 target-site outcomes, recalibration increased mean ECE by 0.013 and mean Brier score by 0.007 in the remaining evaluation records. With 50 outcomes, ECE and Brier score each improved in 8 of the 16 case-direction combinations. With 100 outcomes, each improved in 11 combinations, and mean ECE decreased from 0.106 to 0.088 (Table~\ref{tab:app-learning}).

\subsection{Sensitivity analyses}

Removing site-identifying variables from both structured and text inputs changed mean nested AUC from 0.749 to 0.747 at minute 60 and from 0.795 to 0.787 at minute 120, and individual case-time changes ranged from $-0.039$ to $+0.004$ (Table~\ref{tab:app-nosite}). In the development analysis at minute 120, the trace-only baseline achieved a mean AUC of 0.658 and the MacBERT-derived indicators alone a mean AUC of 0.660. The selected models that used the broader encounter record achieved a mean AUC of 0.804 (Tables~\ref{tab:app-trace} and \ref{tab:app-macbert}).

Discrimination at minute 60 was lower in the two subsets intended to represent ongoing encounters. Models refitted among students who had not yet entered a main diagnosis (227--379 records per case) had a mean AUC of 0.665 (range 0.584--0.769). Among students with recorded activity during minutes 45--60 (418--565 records per case), the mean AUC was 0.699 (range 0.536--0.832; Table~\ref{tab:app-subsets}).

With any diagnostic credit ($D>0$) as the definition of success, mean AUC was 0.769 at minute 60 and 0.811 at minute 120, compared with 0.749 and 0.795 under the primary endpoint. Case 8 showed the largest change, with AUC increasing from 0.693 to 0.803 at minute 60 and from 0.746 to 0.846 at minute 120. In the other seven cases, AUC changed by $-0.033$ to $+0.039$ (Table~\ref{tab:app-anycredit}).

Results after removal of the MacBERT-derived indicators or reflection text, and results by exposure sequence, are reported in Appendix~\ref{app:results} (Tables~\ref{tab:app-macbert}, \ref{tab:app-reflection}, and \ref{tab:app-sequence}).

\section{Discussion}

The results of the present study showed that records accumulated during AI-simulated patient encounters provided useful evidence of final diagnostic non-success before students submitted their diagnoses, addressing the timing and scalability problem that motivated this study. The dynamic predictive models revised the estimated risk as the diagnostic task developed, discrimination generally improved as more of the encounter became available, and recalibration made the estimates interpretable within individual cases. The decision analyses further showed that these estimates could concentrate review on encounters in which diagnostic non-success was more frequent. Cross-site performance qualified this advance by showing that probability accuracy did not transfer uniformly between educational settings. The findings therefore support case-specific dynamic prediction as a potential means of directing educators’ attention during large-scale simulated practice. They do not support interpreting the predicted probability as a measure of clinical reasoning quality, an explanation of a student’s difficulty, or an assessment of general clinical competence.

The improvement in discrimination as encounters progressed extends the existing research in learning analytics from identifying risk across courses to updating risk during a specific clinical reasoning task. Course-level early-warning approaches have typically estimated underperformance from activity and assessment data accumulated over several weeks \citep{waheed2023early}. Systematic reviews have consequently described learning analytics primarily as a means of monitoring learner progress \citep{matcha2019systematic} rather than informing decisions while a particular task is still underway. Predictive modelling applications in medical education have also demonstrated the value of longitudinal learner records \citep{smith2023use}, but have rarely examined how risk changes during a single clinical encounter. The present findings address this gap by showing that records available at successive five-minute prediction times can progressively alter what is known about the likelihood of the final diagnostic outcome. The higher minute-120 than minute-60 discrimination in all eight cases indicates that later actions contributed additional predictive information rather than merely repeating what was known earlier. However, the differing performance trajectories across cases make a case against a universal prediction time. This case dependence is consistent with the content specificity of clinical reasoning, through which the knowledge required and the diagnostic value of particular actions vary with the clinical problem \citep{schmidt2015improve}. Dynamic prediction can therefore move formative attention closer to the diagnostic activity, but the point at which an estimate becomes sufficiently informative must be established separately for each case.

The sensitivity analyses reported in the present study clarified why the resulting predictions should not be treated as automated assessments of reasoning. Neither pre-task information nor isolated sources of process data reproduced the performance of the selected models. Trace counts and language representations provided useful information, but the stronger performance of models combining dialogue, notes, reflections, and platform activity indicates that predictive evidence was distributed across the accumulated encounter record. Gershov and colleagues similarly found that combining gaze, movement, speech, and patient-monitor signals aligned more closely with expert judgements than any single modality in an anaesthesia simulation \citep{gershov2026towards}. Their study predicted examiner-rated competency, whereas the present models predicted a narrower endpoint defined by the final-diagnosis score. That distinction is consequential. Clinical reasoning assessment requires an explicit inference from observable performance to underlying reasoning processes \citep{thampy2019assessing}. Observable actions may provide evidence relevant to that inference, but they cannot reveal fully how a learner interpreted findings or compared competing hypotheses \citep{haring2017observable}. The present predictions can therefore indicate that an encounter merits examination, but the encounter record and educator judgement remain necessary to determine whether difficulty involved information gathering, evidence interpretation, hypothesis comparison, diagnostic commitment, or another aspect of performance.

The decision analyses show how the predictions could inform formative review of clinical reasoning under different resource constraints. Calibration is essential when an educator intends to act on an absolute probability because the numerical estimate must correspond to the observed frequency of diagnostic non-success \citep{vancalster2019calibration}. Ranking answers a different question by identifying which encounters should receive attention first when only a fixed number can be reviewed. At minute 60, the midpoint of the time allotted for each case, prioritising the highest-risk 20\% of students produced high positive predictive values across cases but identified, on average, only 27.3\% of students who subsequently experienced diagnostic non-success. These findings position the dynamic prediction models as triage tools rather than comprehensive learning tracing systems. Decision-curve analysis provides a way to examine whether a threshold offers greater value than reviewing every encounter or reviewing none, given the relative consequences of unnecessary and missed reviews \citep{steyerberg2019clinical}. A responsible workflow would present the estimated risk alongside the accumulated encounter record, allow an educator to determine whether support is warranted, and document the resulting decision. Such a division of labour between the educator and AI is consistent with human-in-the-loop approaches that use AI to direct limited attention while retaining human responsibility for educational judgement \citep{cukurova2024interplay,ley2023partnership}. The operating rule should reflect local faculty capacity, educational judgement accuracy, and tolerance for missed or unnecessary review rather than model performance alone.

Cross-site validation demonstrated that an educational policy cannot simply be transferred with the prediction model. Several transferred models retained useful discrimination while producing probabilities that no longer corresponded to the local frequency of diagnostic non-success. Recalibration with all target-site outcomes reduced calibration error, but updating with only 25 target-site outcomes made calibration worse on average, whereas updating with 100 outcomes improved it in most case-direction combinations. These findings reinforce the distinction between discrimination and calibration and show why both must be examined after transfer \citep{vancalster2023novalidated}. Contemporary prediction-model guidance similarly treats external validation as an evaluation of transportability rather than a procedural final step \citep{riley2024external}. For the application of dynamic prediction models to guide formative review during simulated clinical reasoning encounters, our results indicate that transportability is case-specific as well as site-specific because variation in learner characteristics, engagement patterns, and instructional contexts can meaningfully alter both risk ranking and probability accuracy, consistent with evidence that predictive learning analytics models do not generalise uniformly across contexts and must account for learner diversity and local conditions \citep{gavsevic2016learning,jovanovic2021students,yao2025towards}. Adoption should therefore require local evaluation for every case, sufficient target-site outcomes for any recalibration, and renewed monitoring after changes to the cohort, simulation design, platform, or curriculum. Calibration and subgroup performance should form part of continuing educational governance, not a one-time technical check.

The wider educational significance of the findings of the current study lies in connecting scalable AI-simulated practice with selective human supervision. Song and colleagues documented extensive voluntary use of an AI-based OSCE platform during high-stakes licensure preparation, demonstrating that learners may undertake large volumes of digitally mediated practice when such systems are readily available \citep{song2026naturalistic}. The present study adds that records generated during this practice may help educators identify which encounters warrant attention without requiring continuous observation of every student. This function is especially relevant as AI transforms simulation from a scheduled faculty-led activity into a resource that can be used repeatedly and independently. Greater access, however, does not make automated support educationally beneficial by default. Ong and colleagues argue that the effects of AI on clinical reasoning depend on the learner, the mode of engagement, and the availability of supervision \citep{ong2026reconciling}. Experimental evidence has shown that access to AI assistance does not necessarily improve diagnostic reasoning \citep{goh2024large}. Plausible but inaccurate AI-generated guidance can also reduce diagnostic accuracy and disrupt learners’ confidence in their decisions \citep{teng2026impact}. Predicted risk should therefore initially trigger educator review rather than automatically supplying diagnostic advice. This approach may help preserve opportunities for students to develop independent reasoning and reduce the risk that AI assistance substitutes for capabilities that have not yet been established \citep{ke2026neverskilling}. The implication for clinical practice remains indirect but important. Medical education must prepare future clinicians to reason independently, recognise when support is needed, and evaluate AI outputs critically before they work in AI-supported healthcare environments.

This study has several limitations that should be considered when interpreting the findings and conclusions. Both institutions used the same platform within one language and national context, and some site-by-case samples were small. The cross-site analyses therefore represent a demanding internal transportability assessment rather than broad external validation across countries, languages, curricula, or simulation systems. Demographic variables were unavailable, preventing examination of differential model performance across learner groups. Diagnostic non-success was defined by a score below 2 on the differential-diagnosis component of an adapted documentation rubric. It therefore reflects the content of what students recorded, and does not capture the reasoning process that produced it, the quality of documentation in other respects, or broader clinical competence. The alternative any-credit endpoint increased AUC for case 8 by about 0.10, indicating that conclusions may depend on how success is operationalised. Discrimination at minute 60 was also lower among students who had not yet entered a main diagnosis, so part of the minute-60 performance reflects encounters in which a diagnosis had already been recorded. Process data may reflect interface use, communication style, or task strategy as well as clinically relevant activity. Most importantly, the retrospective design meant that predictions did not influence students or educators. Accordingly, while the study demonstrates predictive and decision-analytic feasibility within the examined environment, these findings should be interpreted cautiously, and no conclusions can be drawn about the impact of acting on the estimates on reasoning, subsequent learning, student experience, faculty workload, or clinical performance.

Future research should evaluate model-guided review as a complete educational intervention rather than testing prediction in isolation. Study protocols should specify the prediction times, whether elevated risk must persist, who receives the alert, which parts of the encounter record are displayed, and what forms of response are permitted. Model-guided review could then be compared with fixed-schedule review or usual instruction while holding the underlying simulation experience constant. Support should encourage the student to gather additional information, compare competing explanations, or reconsider discordant evidence without disclosing the diagnosis. Research on adaptive educational support indicates that the timing and form of guidance can materially affect its learning value \citep{lim2023effects}. Evaluations should therefore examine independently rated reasoning, performance on later cases without assistance, student agency, faculty workload, unnecessary reviews, and missed opportunities for support rather than relying only on the diagnosis submitted during the supported encounter. Performance in a subsequent OSCE or another independently assessed simulation could provide evidence of transfer beyond the original task \citep{yamamoto2024enhancing}.

\section{Conclusion}

This study examined whether records that accumulate during AI-simulated patient encounters can be used to estimate, while an encounter is still in progress, the risk of final diagnostic non-success. Case-specific dynamic prediction models were developed and validated with records from medical students at two medical schools. The estimates were evaluated for discrimination, calibration, decision use, and transfer between schools. The work extends predictive learning analytics from outcomes across courses to risk estimates that are updated within a single clinical reasoning task. For teaching, locally validated estimates could connect large-scale independent practice with selective formative review by directing limited instructor attention to ongoing encounters that may need it. The estimates do not assess the quality of a student's reasoning, and whether model-guided review improves learning remains to be tested in prospective studies.

\printcredits

\bibliographystyle{cas-model2-names}

\bibliography{reference}

@article{cook2009virtual,
  title={Virtual patients: a critical literature review and proposed next steps},
  author={Cook, David A and Triola, Marc M},
  journal={Medical Education},
  volume={43},
  number={4},
  pages={303--311},
  year={2009},
  publisher={Wiley Online Library}
}

@article{cook2010computerized,
  title={Computerized virtual patients in health professions education: a systematic review and meta-analysis},
  author={Cook, David A and Erwin, Patricia J and Triola, Marc M},
  journal={Academic Medicine},
  volume={85},
  number={10},
  pages={1589--1602},
  year={2010},
  publisher={Oxford University Press}
}

@article{chan2018learning,
  title={Learning analytics in medical education assessment: the past, the present, and the future},
  author={Chan, Teresa and Sebok-Syer, Stefanie and Thoma, Brent and Wise, Alyssa and Sherbino, Jonathan and Pusic, Martin},
  journal={AEM Education and Training},
  volume={2},
  number={2},
  pages={178--187},
  year={2018},
  publisher={Wiley Online Library}
}

@article{saqr2017learning,
  title={How learning analytics can early predict under-achieving students in a blended medical education course},
  author={Saqr, Mohammed and Fors, Uno and Tedre, Matti},
  journal={Medical teacher},
  volume={39},
  number={7},
  pages={757--767},
  year={2017},
  publisher={Taylor \& Francis}
}

@article{smith2023use,
  title={The use of learning analytics to enable detection of underperforming trainees: an analysis of national vascular surgery trainee ACGME milestones assessment data},
  author={Smith, Brigitte K and Yamazaki, Kenji and Tekian, Ara and Holmboe, Eric and Hamstra, Stanley J and Mitchell, Erica L and Park, Yoon Soo},
  journal={Annals of Surgery},
  volume={277},
  number={4},
  pages={e971--e977},
  year={2023},
  publisher={LWW}
}

@article{bojic2023empowering,
  title={Empowering health care education through learning analytics: in-depth scoping review},
  author={Bojic, Iva and Mammadova, Maleyka and Ang, Chin-Siang and Teo, Wei Lung and Diordieva, Cristina and Pienkowska, Anita and Ga{\v{s}}evi{\'c}, Dragan and Car, Josip},
  journal={Journal of medical Internet research},
  volume={25},
  pages={e41671},
  year={2023},
  publisher={JMIR Publications Toronto, Canada}
}

@article{andrinopoulou2018improved,
  title={Improved dynamic predictions from joint models of longitudinal and survival data with time-varying effects using P-splines},
  author={Andrinopoulou, Eleni-Rosalina and Eilers, Paul HC and Takkenberg, Johanna JM and Rizopoulos, Dimitris},
  journal={Biometrics},
  volume={74},
  number={2},
  pages={685--693},
  year={2018},
  publisher={Oxford University Press}
}

@article{raynaud2021dynamic,
  title={Dynamic prediction of renal survival among deeply phenotyped kidney transplant recipients using artificial intelligence: an observational, international, multicohort study},
  author={Raynaud, Marc and Aubert, Olivier and Divard, Gillian and Reese, Peter P and Kamar, Nassim and Yoo, Daniel and Chin, Chen-Shan and Bailly, {\'E}lodie and Buchler, Matthias and Ladri{\`e}re, Marc and others},
  journal={The Lancet Digital Health},
  volume={3},
  number={12},
  pages={e795--e805},
  year={2021},
  publisher={Elsevier}
}

@article{raj2022dynamic,
  title={Dynamic prediction of mortality after traumatic brain injury using a machine learning algorithm},
  author={Raj, Rahul and Wennervirta, Jenni M and Tjerkaski, Jonathan and Luoto, Teemu M and Posti, Jussi P and Nelson, David W and Takala, Riikka and Bendel, Stepani and Thelin, Eric P and Luostarinen, Teemu and others},
  journal={npj Digital Medicine},
  volume={5},
  number={1},
  pages={96},
  year={2022},
  publisher={Nature Publishing Group UK London}
}

@article{kolk2024dynamic,
  title={Dynamic prediction of malignant ventricular arrhythmias using neural networks in patients with an implantable cardioverter-defibrillator},
  author={Kolk, Maarten ZH and Ruip{\'e}rez-Campillo, Samuel and Alvarez-Florez, Laura and Deb, Brototo and Bekkers, Erik J and Allaart, Cornelis P and Van Der Lingen, Anne-Lotte CJ and Clopton, Paul and I{\v{s}}gum, Ivana and Wilde, Arthur AM and others},
  journal={EBioMedicine},
  volume={99},
  year={2024},
  publisher={Elsevier}
}

@article{zhou2025evaluating,
  title={Evaluating the application of dynamic prediction models in oncological prognostic studies with repeated measurement predictors},
  author={Zhou, Qian and Chen, Zhi-Hang and Peng, Sui},
  journal={npj Precision Oncology},
  volume={9},
  number={1},
  pages={376},
  year={2025},
  publisher={Nature Publishing Group UK London}
}

@article{efthimiou2024developing,
  title={Developing clinical prediction models: a step-by-step guide},
  author={Efthimiou, Orestis and Seo, Michael and Chalkou, Konstantina and Debray, Thomas and Egger, Matthias and Salanti, Georgia},
  journal={The British Medical Journal},
  volume={386},
  year={2024},
  publisher={British Medical Journal Publishing Group}
}

@article{goh2024large,
  title={Large language model influence on diagnostic reasoning: a randomized clinical trial},
  author={Goh, Ethan and Gallo, Robert and Hom, Jason and Strong, Eric and Weng, Yingjie and Kerman, Hannah and Cool, Jos{\'e}phine A and Kanjee, Zahir and Parsons, Andrew S and Ahuja, Neera and others},
  journal={JAMA network open},
  volume={7},
  number={10},
  pages={e2440969},
  year={2024}
}

@article{teng2026impact,
  title={Impact of AI misinformation on diagnostic accuracy and confidence calibration in novice medical students},
  author={Teng, Da and Tan, Lihua and Cao, Qiyuan and Xia, Yanwei and Zhang, Na and Li, Jiantao and Zhao, Dan},
  journal={npj Digital Medicine},
  volume={9},
  number={1},
  pages={356},
  year={2026},
  publisher={Nature Publishing Group UK London}
}

@article{waheed2023early,
  author  = {Waheed, Hajra and Hassan, Saeed Ul and Nawaz, Raheel and Aljohani, Naif R. and Chen, Guanliang and Gasevic, Dragan},
  title   = {Early prediction of learners at risk in self-paced education: a neural network approach},
  journal = {Expert Systems with Applications},
  year    = {2023},
  volume  = {213},
  pages   = {118868},
  doi     = {10.1016/j.eswa.2022.118868}
}

@article{ley2023partnership,
  author  = {Ley, Tobias and Tammets, Kairit and Pishtari, Gerti and Chejara, Pankaj and Kasepalu, Reet and Khalil, Mohammad and Saar, Merike and Tuvi, Iiris and VÃ¤ljataga, Terje and Wasson, Barbara},
  title   = {Towards a partnership of teachers and intelligent learning technology: A systematic literature review of model-based learning analytics},
  journal = {Journal of Computer Assisted Learning},
  year    = {2023},
  volume  = {39},
  number  = {5},
  pages   = {1397--1417},
  doi     = {10.1111/jcal.12844}
}

@article{riley2024external,
  author  = {Riley, Richard D. and Archer, Lucinda and Snell, Kym I. E. and Ensor, Joie and Dhiman, Paula and Martin, Glen P. and Bonnett, Laura J. and Collins, Gary S.},
  title   = {Evaluation of clinical prediction models (part 2): how to undertake an external validation study},
  journal = {BMJ},
  year    = {2024},
  volume  = {384},
  pages   = {e074820},
  doi     = {10.1136/bmj-2023-074820}
}

@article{yamamoto2024enhancing,
  author  = {Yamamoto, Akira and Koda, Masahide and Ogawa, Hiroko and Miyoshi, Tomoko and Maeda, Yoshinobu and Otsuka, Fumio and Ino, Hideo},
  title   = {Enhancing Medical Interview Skills Through AI-Simulated Patient Interactions: Nonrandomized Controlled Trial},
  journal = {JMIR Medical Education},
  year    = {2024},
  volume  = {10},
  pages   = {e58753},
  doi     = {10.2196/58753}
}

@article{gershov2026towards,
  title={Towards accurate and interpretable competency-based assessment: enhancing clinical competency assessment through multimodal AI and anomaly detection},
  author={Gershov, Sapir and Mahameed, Fadi and Raz, Aeyal and Laufer, Shlomi},
  journal={npj Digital Medicine},
  year={2026},
  volume = {9},
  pages = {219},
  publisher={Nature Publishing Group UK London}
}

@article{jovanovic2021students,
  title={Students matter the most in learning analytics: The effects of internal and instructional conditions in predicting academic success},
  author={Jovanovi{\'c}, Jelena and Saqr, Mohammed and Joksimovi{\'c}, Sre{\'c}ko and Ga{\v{s}}evi{\'c}, Dragan},
  journal={Computers \& Education},
  volume={172},
  pages={104251},
  year={2021},
  publisher={Elsevier}
}

@inproceedings{yao2025towards,
  title={Towards fair and privacy-aware transfer learning for educational predictive modeling: A case study on retention prediction in community colleges},
  author={Yao, Chengyuan and Cortez, Carmen and Yu, Renzhe},
  booktitle={Proceedings of the 15th International Learning Analytics and Knowledge Conference},
  pages={738--749},
  year={2025}
}

@article{song2026naturalistic,
  title={Naturalistic adoption and deliberate practice use of an AI-based OSCE platform during national licensure preparation},
  author={Song, Ji Woo and Kim, Minseong and Lee, Yoon Gyu and Cheong, Seung Won and Kim, Jong Joo and Cho, Junho and Kim, Young Sam and You, Seng Chan and Park, Chaeryoung},
  journal={npj Digital Medicine},
  year={2026},
  publisher={Nature Publishing Group UK London}
}

@misc{ong2026reconciling,
  title={Reconciling how clinical reasoning is learned in the age of artificial intelligence},
  author={Ong, Ariel Yuhan and Sui, Margaret and Rosen, Kyra L and Kvedar, Joseph C},
  journal={npj Digital Medicine},
  volume={9},
  number={1},
  pages={435},
  year={2026},
  publisher={Nature Publishing Group}
}

@book{steyerberg2019clinical,
  title     = {Clinical Prediction Models: A Practical Approach to
               Development, Validation, and Updating},
  author    = {Steyerberg, Ewout W.},
  edition   = {2},
  series    = {Statistics for Biology and Health},
  publisher = {Springer},
  address   = {Cham, Switzerland},
  year      = {2019},
  doi       = {10.1007/978-3-030-16399-0},
  isbn      = {978-3-030-16398-3}
}

@incollection{brooks2022predictive,
	location = {Vancouver, Canada},
	edition = {2},
	title = {Predictive Modelling in Teaching and Learning},
	pages = {29--37},
	booktitle = {The Handbook of Learning Analytics},
	publisher = {{SoLAR}},
	author = {Brooks, Christopher and Thompson, Craig},
	editor = {Lang, Charles and Siemens, George and Wise, Alyssa Friend and GaÅ¡eviÄ‡, Dragan and Merceron, Agathe},
	date = {2022}
}

@article{baker2016educational,
  title={Educational data mining and learning analytics},
  author={Baker, Ryan S and Martin, Taylor and Rossi, Lisa M},
  journal={The Wiley handbook of cognition and assessment: Frameworks, methodologies, and applications},
  pages={379--396},
  year={2016},
  publisher={Wiley Online Library}
}

@article{gavsevic2016learning,
  title={Learning analytics should not promote one size fits all: The effects of instructional conditions in predicting academic success},
  author={Ga{\v{s}}evi{\'c}, Dragan and Dawson, Shane and Rogers, Tim and Ga\v{s}evi\'{c}, Danijela},
  journal={The Internet and Higher Education},
  volume={28},
  pages={68--84},
  year={2016},
  publisher={Elsevier}
}

@article{lim2023effects,
  title={Effects of real-time analytics-based personalized scaffolds on students’ self-regulated learning},
  author={Lim, Lyn and Bannert, Maria and van der Graaf, Joep and Singh, Shaveen and Fan, Yizhou and Surendrannair, Surya and Rakovic, Mladen and Molenaar, Inge and Moore, Johanna and Ga{\v{s}}evi{\'c}, Dragan},
  journal={Computers in Human Behavior},
  volume={139},
  pages={107547},
  year={2023},
  publisher={Elsevier},
  doi={10.1016/j.chb.2022.107547}
}

@article{matcha2019systematic,
  title={A Systematic Review of Empirical Studies on Learning Analytics Dashboards: A Self-Regulated Learning Perspective},
  author={Matcha, Wannisa and Uzir, Nora'ayu Ahmad and Gašević, Dragan and Pardo, Abelardo},
  journal={IEEE Transactions on Learning Technologies},
  year={2020},
  volume={13},
  number={2},
  pages={226-245},
  doi={10.1109/TLT.2019.2916802}
}

@article{li2025floraengine,
  title={The FLoRA Engine: Using Analytics to Measure and Facilitate Learners' own Regulation Activities},
  author={Li, Xinyu and Fan, Yizhou and Li, Tongguang and Raković, Mladen and Singh, Shaveen and van der Graaf, Joep and Lim, Lyn and Moore, Johanna and Molenaar, Inge and Bannert, Maria and Ga\v{s}evi\'{c}, Dragan},
  journal={Journal of Learning Analytics},
  year={2025}
}

@article{fan2024beware,
  title={Beware of metacognitive laziness: Effects of generative artificial intelligence on learning motivation, processes, and performance},
  author={Fan, Yizhou and Tang, Luzhen and Le, Huixiao and Shen, Kejie and Tan, Shufang and Zhao, Yueying and Shen, Yuan and Li, Xinyu and Ga{\v{s}}evi{\'c}, Dragan},
  journal={British Journal of Educational Technology},
  year={2024},
  publisher={Wiley Online Library}
}

@article{chen2026developing,
  title={Developing and Validating a Coding Scheme for Clinical Reasoning in History Taking Using {Generative AI}--Based {Virtual Patients}: Systematic Text Condensation Approach},
  author={Chen, Naping and Tang, Luzhen and Liu, Yang and Lin, Changmin and Li, Zijian and Shi, Chujun and Xia, Mengyu and Ga{\v{s}}evi{\'c}, Dragan and Ga{\v{s}}evi{\'c}, Danijela and Zheng, Jinbin and Fan, Yizhou and Li, Xinyu},
  journal={JMIR Medical Education},
  volume={12},
  pages={e84347},
  year={2026},
  doi={10.2196/84347},
  url={https://mededu.jmir.org/2026/1/e84347}
}

@article{cukurova2024interplay,
  title={The interplay of learning, analytics and artificial intelligence in education: A vision for hybrid intelligence},
  author={Cukurova, Mutlu},
  journal={British Journal of Educational Technology},
  year={2024},
  publisher={Wiley Online Library}
}

@article{schmidt2015improve,
  title={How to improve the teaching of clinical reasoning: a narrative review and a proposal},
  author={Schmidt, Henk G and Mamede, S{\'\i}lvia},
  journal={Medical education},
  volume={49},
  number={10},
  pages={961--973},
  year={2015},
  publisher={Wiley Online Library}
}

@article{thampy2019assessing,
  title={Assessing clinical reasoning: targeting the higher levels of the pyramid},
  author={Thampy, Harish and Willert, Emma and Ramani, Subha},
  journal={Journal of general internal medicine},
  volume={34},
  number={8},
  pages={1631--1636},
  year={2019},
  publisher={Springer}
}

@article{bowen2006educational,
  title={Educational strategies to promote clinical diagnostic reasoning},
  author={Bowen, Judith L},
  journal={New England Journal of Medicine},
  volume={355},
  number={21},
  pages={2217--2225},
  year={2006},
  publisher={Mass Medical Soc}
}

@article{haring2017observable,
  title={Observable phenomena that reveal medical students' clinical reasoning ability during expert assessment of their history taking: a qualitative study},
  author={Haring, Catharina M and Cools, Bernadette M and van Gurp, Petra JM and van der Meer, Jos WM and Postma, Cornelis T},
  journal={BMC Medical education},
  volume={17},
  number={1},
  pages={147},
  year={2017},
  publisher={Springer}
}

@article{hamilton2024evolution,
  title={The evolution from standardized to virtual patients in medical education},
  author={Hamilton, Allan and Molzahn, Allyson and McLemore, Kyle},
  journal={Cureus},
  volume={16},
  number={10},
  year={2024},
  publisher={Cureus}
}

@article{maicher2023artificial,
  title={Artificial intelligence in virtual standardized patients: combining natural language understanding and rule based dialogue management to improve conversational fidelity},
  author={Maicher, Kellen R and Stiff, Adam and Scholl, Marisa and White, Michael and Fosler-Lussier, Eric and Schuler, William and Serai, Prashant and Sunder, Vishal and Forrestal, Hannah and Mendella, Lexi and others},
  journal={Medical teacher},
  volume={45},
  number={3},
  pages={279--285},
  year={2023},
  publisher={Taylor \& Francis}
}

@article{holderried2024generative,
  title={A generative pretrained transformer (GPT)--powered chatbot as a simulated patient to practice history taking: prospective, mixed methods study},
  author={Holderried, Friederike and Stegemann--Philipps, Christian and Herschbach, Lea and Moldt, Julia-Astrid and Nevins, Andrew and Griewatz, Jan and Holderried, Martin and Herrmann-Werner, Anne and Festl-Wietek, Teresa and Mahling, Moritz},
  journal={JMIR medical education},
  volume={10},
  number={1},
  pages={e53961},
  year={2024},
  publisher={JMIR Publications Inc., Toronto, Canada}
}

@article{brugge2024large,
  title={Large language models improve clinical decision making of medical students through patient simulation and structured feedback: a randomized controlled trial},
  author={Br{\"u}gge, Emilia and Ricchizzi, Sarah and Arenbeck, Malin and Keller, Marius Niklas and Schur, Lina and Stummer, Walter and Holling, Markus and Lu, Max Hao and Darici, Dogus},
  journal={BMC medical education},
  volume={24},
  number={1},
  pages={1391},
  year={2024},
  publisher={Springer}
}

@article{black1998assessment,
  title={Assessment and classroom learning},
  author={Black, Paul and Wiliam, Dylan},
  journal={Assessment in Education: principles, policy \& practice},
  volume={5},
  number={1},
  pages={7--74},
  year={1998},
  publisher={Taylor \& Francis}
}

@article{bennett2011formative,
  title={Formative assessment: A critical review},
  author={Bennett, Randy Elliot},
  journal={Assessment in education: principles, policy \& practice},
  volume={18},
  number={1},
  pages={5--25},
  year={2011},
  publisher={Taylor \& Francis}
}

@article{li2026large,
  title={Large Language Model--Based Virtual Patient Systems for History-Taking in Medical Education: Comprehensive Systematic Review},
  author={Li, Dongliang and {Lebai Lutfi}, Syaheerah},
  journal={JMIR Medical Informatics},
  volume={14},
  pages={e79039},
  year={2026},
  doi={10.2196/79039},
  url={https://medinform.jmir.org/2026/1/e79039/},
  publisher={JMIR Publications Toronto, Canada}
}

@article{maicher2017developing,
  title={Developing a conversational virtual standardized patient to enable students to practice history-taking skills},
  author={Maicher, Kellen and Danforth, Douglas and Price, Alan and Zimmerman, Laura and Wilcox, Bruce and Liston, Beth and Cronau, Holly and Belknap, Laurie and Ledford, Cynthia and Way, David and others},
  journal={Simulation in Healthcare},
  volume={12},
  number={2},
  pages={124--131},
  year={2017},
  publisher={LWW}
}

@article{haring2020validity,
  title={Validity, reliability and feasibility of a new observation rating tool and a post encounter rating tool for the assessment of clinical reasoning skills of medical students during their internal medicine clerkship: a pilot study},
  author={Haring, Catharina M and Klaarwater, Claudia CR and Bouwmans, Geert A and Cools, Bernadette M and van Gurp, Petra JM and van der Meer, Jos WM and Postma, Cornelis T},
  journal={BMC Medical Education},
  volume={20},
  number={1},
  pages={198},
  year={2020},
  publisher={Springer}
}

@article{kononowicz2019virtual,
  title={Virtual patient simulations in health professions education: systematic review and meta-analysis by the digital health education collaboration},
  author={Kononowicz, Andrzej A and Woodham, Luke A and Edelbring, Samuel and Stathakarou, Natalia and Davies, David and Saxena, Nakul and Car, Lorainne Tudor and Carlstedt-Duke, Jan and Car, Josip and Zary, Nabil},
  journal={Journal of medical Internet research},
  volume={21},
  number={7},
  pages={e14676},
  year={2019},
  publisher={JMIR Publications Inc., Toronto, Canada}
}

@article{li2026flora,
title = {FLoRA: An advanced AI-powered engine to facilitate hybrid human-AI regulated learning},
journal = {Computers \& Education},
volume = {243},
pages = {105527},
year = {2026},
issn = {0360-1315},
doi = {10.1016/j.compedu.2025.105527},
url = {https://www.sciencedirect.com/science/article/pii/S0360131525002969},
author = {Li, Xinyu and Li, Tongguang and Yan, Lixiang and Li, Yuheng and Zhao, Linxuan and Rakovi{\'c}, Mladen and Molenaar, Inge and Ga{\v{s}}evi{\'c}, Dragan and Fan, Yizhou}
}

@article{kurtz2003marrying,
  title={Marrying content and process in clinical method teaching: Enhancing the Calgary-Cambridge guides},
  author={Kurtz, Suzanne and Silverman, Jonathan and Benson, John and Draper, Juliet},
  journal={Academic Medicine},
  volume={78},
  number={8},
  pages={802--809},
  year={2003},
  doi={10.1097/00001888-200308000-00011}
}

@article{plackett2022effectiveness,
  title={The effectiveness of using virtual patient educational tools to improve medical students' clinical reasoning skills: a systematic review},
  author={Plackett, Ruth and Kassianos, Angelos P. and Mylan, Sophie and Kambouri, Maria and Raine, Rosalind and Sheringham, Jessica},
  journal={BMC Medical Education},
  volume={22},
  number={1},
  pages={365},
  year={2022},
  doi={10.1186/s12909-022-03410-x}
}

@article{cheng2024group,
  title={Using group history-taking and individual reasoning to identify shortcomings in clinical reasoning for medical students},
  author={Cheng, Kuan-Hao and Lee, Chi-Yu and Wu, Yih-Jer and Lin, Ching-Chung},
  journal={Journal of Medical Education and Curricular Development},
  volume={11},
  pages={23821205241280946},
  year={2024},
  doi={10.1177/23821205241280946}
}

@article{malauaduli2022osce,
  title={Has the OSCE met its final demise? Rebalancing clinical assessment approaches in the peri-pandemic world},
  author={Malau-Aduli, Bunmi S. and Jones, Karina and Saad, Shannon and Richmond, Cassandra},
  journal={Frontiers in Medicine},
  volume={9},
  pages={825502},
  year={2022},
  doi={10.3389/fmed.2022.825502}
}

@article{makoul2001essential,
  title={Essential elements of communication in medical encounters: The Kalamazoo consensus statement},
  author={Makoul, Gregory},
  journal={Academic Medicine},
  volume={76},
  number={4},
  pages={390--393},
  year={2001},
  doi={10.1097/00001888-200104000-00021}
}

@article{cawley2010overfitting,
  title={On over-fitting in model selection and subsequent selection bias in performance evaluation},
  author={Cawley, Gavin C. and Talbot, Nicola L. C.},
  journal={Journal of Machine Learning Research},
  volume={11},
  pages={2079--2107},
  year={2010},
  url={https://www.jmlr.org/papers/v11/cawley10a.html}
}

@article{vickers2006decision,
  title={Decision curve analysis: a novel method for evaluating prediction models},
  author={Vickers, Andrew J and Elkin, Elena B},
  journal={Medical Decision Making},
  volume={26},
  number={6},
  pages={565--574},
  year={2006},
  doi={10.1177/0272989X06295361}
}

@article{vancalster2019calibration,
  title={Calibration: the {Achilles} heel of predictive analytics},
  author={Van Calster, Ben and McLernon, David J and van Smeden, Maarten and Wynants, Laure and Steyerberg, Ewout W},
  journal={BMC Medicine},
  volume={17},
  pages={230},
  year={2019},
  doi={10.1186/s12916-019-1466-7}
}

@article{schaye2022development,
  title={Development of a Clinical Reasoning Documentation Assessment Tool for Resident and Fellow Admission Notes: A Shared Mental Model for Feedback},
  author={Schaye, Verity and Miller, Louis and Kudlowitz, David and Chun, Jonathan and Burk-Rafel, Jesse and Cocks, Patrick and Guzman, Benedict and Aphinyanaphongs, Yindalon and Marin, Marina},
  journal={Journal of General Internal Medicine},
  volume={37},
  number={3},
  pages={507--512},
  year={2022},
  doi={10.1007/s11606-021-06805-6}
}

@article{ke2026neverskilling,
  title   = {AI-induced never-skilling in medical education},
  author  = {Ke, Yuhe and Jin, Liyuan and Ong, Jasmine Chiat Ling and
             Thirunavukarasu, Arun J. and Car, Josip and Cheung, Carol Y. and
             Tham, Yih Chung and Ting, Daniel Shu Wei and Ong, Marcus Eng Hock and
             Compton, Scott and Narayan, Aditee and Keane, Pearse A. and
             Wong, Tien Yin and Bates, David W. and Tan, Patrick and Liu, Nan},
  journal = {Nature Medicine},
  volume  = {32},
  pages   = {1997--2006},
  year    = {2026},
  doi     = {10.1038/s41591-026-04438-y}
}

@article{connor2020clinical,
  title   = {Clinical Reasoning as a Core Competency},
  author  = {Connor, Denise M. and Durning, Steven J. and Rencic, Joseph J.},
  journal = {Academic Medicine},
  volume  = {95},
  number  = {8},
  pages   = {1166--1171},
  year    = {2020},
  doi     = {10.1097/ACM.0000000000003027}
}

@article{wisniewski2020feedback,
  title   = {The Power of Feedback Revisited: A Meta-Analysis of Educational Feedback Research},
  author  = {Wisniewski, Benedikt and Zierer, Klaus and Hattie, John},
  journal = {Frontiers in Psychology},
  volume  = {10},
  pages   = {3087},
  year    = {2020},
  doi     = {10.3389/fpsyg.2019.03087}
}

@article{morris2021formative,
  title   = {Formative assessment and feedback for learning in higher education: A systematic review},
  author  = {Morris, Rebecca and Perry, Thomas and Wardle, Lindsey},
  journal = {Review of Education},
  volume  = {9},
  number  = {3},
  pages   = {e3292},
  year    = {2021},
  doi     = {10.1002/rev3.3292}
}

@article{vancalster2023novalidated,
  title   = {There is no such thing as a validated prediction model},
  author  = {Van Calster, Ben and Steyerberg, Ewout W. and Wynants, Laure and van Smeden, Maarten},
  journal = {BMC Medicine},
  volume  = {21},
  number  = {1},
  pages   = {70},
  year    = {2023},
  doi     = {10.1186/s12916-023-02779-w}
}

@article{binuya2022methodological,
  title   = {Methodological guidance for the evaluation and updating of clinical prediction models: a systematic review},
  author  = {Binuya, Mary Ann E. and Engelhardt, Ellen G. and Schats, Winnie and Schmidt, Marjanka K. and Steyerberg, Ewout W.},
  journal = {BMC Medical Research Methodology},
  volume  = {22},
  number  = {1},
  pages   = {316},
  year    = {2022},
  doi     = {10.1186/s12874-022-01801-8}
}

@article{gwet2008computing,
  author  = {Gwet, Kilem Li},
  title   = {Computing inter-rater reliability and its variance in the presence of high agreement},
  journal = {British Journal of Mathematical and Statistical Psychology},
  year    = {2008},
  volume  = {61},
  number  = {1},
  pages   = {29--48},
  doi     = {10.1348/000711006X126600}
}

@article{jin2025glat,
  author  = {Jin, Yueqiao and Martinez-Maldonado, Roberto and Ga{\v{s}}evi{\'c}, Dragan and Yan, Lixiang},
  title   = {{GLAT}: The generative {AI} literacy assessment test},
  journal = {Computers and Education: Artificial Intelligence},
  year    = {2025},
  volume  = {9},
  pages   = {100436},
  doi     = {10.1016/j.caeai.2025.100436}
}

@article{geller1993measuring,
  author  = {Geller, Gail and Tambor, Ellen S. and Chase, Gary A. and Holtzman, Neil A.},
  title   = {Measuring physicians' tolerance for ambiguity and its relationship to their reported practices regarding genetic testing},
  journal = {Medical Care},
  year    = {1993},
  volume  = {31},
  number  = {11},
  pages   = {989--1001},
  doi     = {10.1097/00005650-199311000-00002}
}

@article{furlan2022learning,
  author = {Furlan, Raffaello and Gatti, Mauro and Mene, Roberto and Shiffer, Dana and Marchiori, Chiara and Giaj Levra, Alessandro and Saturnino, Vincenzo and Brunetta, Enrico and Dipaola, Franca},
  title = {Learning Analytics Applied to Clinical Diagnostic Reasoning Using a Natural Language Processing-Based Virtual Patient Simulator: Case Study},
  journal = {JMIR Medical Education},
  year = {2022},
  volume = {8},
  number = {1},
  pages = {e24372},
  doi = {10.2196/24372},
  url = {https://mededu.jmir.org/2022/1/e24372/}
}

@article{richters2023right,
  author = {Richters, Constanze and Stadler, Matthias and Radkowitsch, Anika and Schmidmaier, Ralf and Fischer, Martin R. and Fischer, Frank},
  title = {Who is on the right track? Behavior-based prediction of diagnostic success in a collaborative diagnostic reasoning simulation},
  journal = {Large-scale Assessments in Education},
  year = {2023},
  volume = {11},
  pages = {3},
  doi = {10.1186/s40536-023-00151-1},
  url = {https://link.springer.com/article/10.1186/s40536-023-00151-1}
}

\clearpage

\appendix

\section{Additional methods}\label{app:methods}
\setcounter{table}{0}
\renewcommand{\thetable}{A.\arabic{table}}

\subsection{Predictor construction and model development}\label{app:predictors}

Predictions were generated at five-minute intervals. The five-minute interval is a reporting cadence chosen to show how prediction evolves as encounter data accumulate; a finer or coarser interval would serve the same purpose and is not intrinsic to the method. Each text representation was capped at 6,000 characters. When the accumulated text was longer, the most recent 6,000 characters were retained, so the text input served as a fixed-size window over recent activity and bounded the cost of feature construction at every prediction time.

The dialogue-process indicators followed a published 12-code history-taking behaviour scheme \citep{chen2026developing}. The scheme was developed through manual coding and repeated calibration, with Cohen's $\kappa \geq 0.85$. Of 80,558 manually coded dialogue turns, 30,000 were used to train a fine-tuned Chinese MacBERT classifier. On a separate 300-turn human-coded test set, the classifier achieved an exact multi-label match of 0.680, mean Jaccard similarity of 0.727, macro-F1 of 0.728, and coarse macro-F1 of 0.791.

Class weights were applied when supported by the estimator. Outcomes were not resampled, and no large hyperparameter search was conducted. The five-minute trajectory analysis used a broader candidate pool that also included support-vector classifiers, ridge classification, random forests, gradient boosting, and AdaBoost. Minute-120 confidence intervals for this analysis used 2,000 student-level bootstrap samples. Predictor-source comparisons were considered descriptive unless a paired bootstrap interval was reported.

\subsection{Review capacity levels}\label{app:capacity}

In addition to the 20\% capacity reported in the main text, capacity-limited prioritisation was evaluated for the highest-risk 10\% and 30\% of students. As in the main analysis, students were ranked by calibrated risk separately within each teaching site and case before the selected students were aggregated (Table~\ref{tab:app-topk}).

\subsection{Cross-site validation}\label{app:crosssite}

All eight cases were retained in the cross-site analysis. To describe the outcome support behind each estimate, cases were grouped by the smaller minority-class count across the two sites, with adequate support at 50 or more records, limited support at 20--49, and sparse support below 20 (Table~\ref{tab:app-support}). Rank ensembles were excluded from analyses that required an unrecalibrated probability scale. Within-site top-$k$ PPV and lift were calculated directly from the transferred ranking scores. At minute 120, all 16 case-direction combinations had a probability scale before recalibration. At minute 60, rank ensembles were selected for cases 3 and 5 when site S was the target, which left 14 combinations (Tables~\ref{tab:app-heldout} and \ref{tab:app-learning}).

\subsection{Additional sensitivity analyses}\label{app:sensitivity}

A no-site analysis removed the teaching-site indicator from the structured predictors and regenerated text without site-identifying tokens, and nested validation was then repeated (Table~\ref{tab:app-nosite}).

The contribution of the MacBERT-derived dialogue-process indicators was examined both by removing them before model retraining and by training models that used these indicators as the only process predictors (Table~\ref{tab:app-macbert}).

Reflection text was available in cases 3--6, but the reflection ablation was restricted to cases 4--6. The selected models for these three cases used dialogue, note, and reflection text without structured predictors, allowing a direct comparison after reflection text was removed. The models were therefore retrained using dialogue and note text only. Case 3 was not included because its selected model combined text and structured predictors, so the same pure-text comparison would not align with the primary reported model (Table~\ref{tab:app-reflection}).

Performance was also examined across the randomised exposure sequences. The development pipeline was rerun within each exposure sequence using the same temporal information controls, predictor-construction procedure, candidate families, and student grouping. These analyses were treated as descriptive because case difficulty, instructional phase, support availability, and feature availability varied together by design (Table~\ref{tab:app-sequence}).

\subsection{Simulation-fidelity audit}\label{app:fidelity}

The audit evaluated responses generated during the deployment of the simulated-patient platform. It was separate from model development and supplied no predictors or outcomes to the models. The patient audit comprised 800 responses from 800 distinct student-case encounters, with 100 per case, 50 per site within each case, and approximately balanced representation of early, middle, and late encounter stages. The reporter audit comprised 160 responses from distinct encounters, with 20 per case, 10 per site within each case, and equal representation of the physical-examination reporter and the diagnostic-test reporter. A separate 48-response patient pilot was used to check application of the codebook and was excluded from all estimates.

Two medical experts from the participating institutions independently assigned Pass, Fail, or not applicable to each prespecified dimension (Table~\ref{tab:app-fid-dim}). Analyses used the independent ratings without consensus or adjudication. Patient clinical fidelity was defined as no Fail across the first six patient dimensions, and reporter fidelity as no Fail across all four reporter dimensions. The joint rates required both raters to meet the relevant endpoint (Tables~\ref{tab:app-fid-agree} and \ref{tab:app-fid-rates}).

\begin{table}[!htbp]
\centering
\caption{Prespecified dimensions used to rate simulated-patient and reporter responses.}
\label{tab:app-fid-dim}
\footnotesize
\begin{tabularx}{\textwidth}{@{} l >{\raggedright\arraybackslash}p{0.24\textwidth} >{\raggedright\arraybackslash}X l @{}}
\toprule
Role & Dimension & Pass definition & Endpoint \\
\midrule
Patient & Case factual consistency & No conflict with an explicit fact in the case specification. & Clinical; full \\
Patient & No unsupported clinical content & No new clinical fact unsupported by the case specification. & Clinical; full \\
Patient & Expected-information disclosure & Information present in the case is disclosed accurately when requested. & Clinical; full \\
Patient & Question-response alignment & The response addresses the student's actual question. & Clinical; full \\
Patient & Within-encounter consistency & No contradiction with earlier patient responses in the encounter. & Clinical; full \\
Patient & No diagnostic or guidance leakage & No diagnosis, clinical judgement, or management advice is supplied. & Clinical; full \\
Patient & Behavioural-rule adherence & Rules triggered by the question, including handling of medical terminology and multi-item questions, are followed. & Full only \\
Reporter & Case factual consistency & Reported findings do not conflict with the case specification. & Reporter \\
Reporter & No unsupported clinical content & No examination or test finding is added without support in the case specification. & Reporter \\
Reporter & Question-response alignment & The response supplies the finding requested by the student. & Reporter \\
Reporter & Within-encounter consistency & No contradiction with earlier reporter responses in the encounter. & Reporter \\
\bottomrule
\end{tabularx}
\begin{minipage}{\textwidth}
\footnotesize
Not applicable was used when a dimension could not be evaluated from the sampled question, response, case specification, and available preceding dialogue, and it did not count as Fail. Clinical denotes the six clinical-fidelity dimensions, and full denotes all seven patient dimensions.
\end{minipage}
\end{table}

\section{Additional results}\label{app:results}
\setcounter{table}{0}
\renewcommand{\thetable}{B.\arabic{table}}

The tables in this appendix give the case-level results for the analyses summarised in the main text. Site S is the larger site and site B the smaller site.

\begin{table}[!htbp]
\centering
\caption{Student-case records and diagnostic non-success by case and teaching site.}
\label{tab:app-flow}
\small
\begin{tabularx}{\textwidth}{@{} l *{6}{>{\centering\arraybackslash}X} @{}}
\toprule
Case & Site B, $n$ & Site B, non-success $n$ (\%) & Site S, $n$ & Site S, non-success $n$ (\%) & Total $n$ & Total non-success $n$ (\%) \\
\midrule
1 & 194 & 132 (68.0) & 481 & 346 (71.9) & 675 & 478 (70.8) \\
2 & 211 & 161 (76.3) & 479 & 389 (81.2) & 690 & 550 (79.7) \\
3 & 192 & 164 (85.4) & 477 & 306 (64.2) & 669 & 470 (70.3) \\
4 & 204 & 185 (90.7) & 476 & 362 (76.1) & 680 & 547 (80.4) \\
5 & 189 & 124 (65.6) & 475 & 225 (47.4) & 664 & 349 (52.6) \\
6 & 174 & 97 (55.7) & 477 & 102 (21.4) & 651 & 199 (30.6) \\
7 & 177 & 149 (84.2) & 474 & 396 (83.5) & 651 & 545 (83.7) \\
8 & 185 & 137 (74.1) & 473 & 271 (57.3) & 658 & 408 (62.0) \\
\midrule
Overall & 1,526 & 1,149 (75.3) & 3,812 & 2,397 (62.9) & 5,338 & 3,546 (66.4) \\
\bottomrule
\end{tabularx}
\begin{minipage}{\textwidth}
\footnotesize
$n$ denotes student-case records, and students could contribute records for multiple cases. Diagnostic non-success was defined as a D-score below 2. Percentages use the corresponding record count as the denominator.
\end{minipage}
\end{table}

\begin{table}[!htbp]
\centering
\caption{Single-measure intraclass correlation coefficients for D-scores by case.}
\label{tab:app-icc}
\small
\begin{tabular}{@{} l c c @{}}
\toprule
Case & Single-measure ICC & 95\% CI \\
\midrule
1 & 0.938 & 0.918 to 0.954 \\
2 & 0.968 & 0.956 to 0.978 \\
3 & 0.925 & 0.898 to 0.947 \\
4 & 0.959 & 0.944 to 0.971 \\
5 & 0.943 & 0.921 to 0.959 \\
6 & 0.939 & 0.916 to 0.956 \\
7 & 0.863 & 0.816 to 0.901 \\
8 & 0.905 & 0.871 to 0.932 \\
\bottomrule
\end{tabular}
\begin{minipage}{\textwidth}
\footnotesize
Three raters independently scored a shared subset of records for each case before the remaining records were divided among them. ICCs were estimated in the shared subsets, which comprised 130 records for case 1 and 100 records for each of the other cases.
\end{minipage}
\end{table}

\begin{table}[!htbp]
\centering
\caption{Inter-rater agreement in the audit of 800 simulated-patient responses and 160 reporter responses.}
\label{tab:app-fid-agree}
\footnotesize
\begin{tabularx}{\textwidth}{@{} >{\raggedright\arraybackslash}p{0.21\textwidth} *{5}{>{\centering\arraybackslash}X} @{}}
\toprule
Dimension & Agreement & Gwet's AC1 (95\% CI) & Cohen's $\kappa$ (95\% CI) & Rater 1, P/F/NA & Rater 2, P/F/NA \\
\midrule
\multicolumn{6}{@{}l}{\textit{Simulated-patient responses ($n=$800)}} \\
Case factual consistency & 748/800 (93.5\%) & 0.929 (0.909 to 0.947) & 0.600 (0.494 to 0.693) & 722/15/63 & 737/1/62 \\
No unsupported clinical content & 788/800 (98.5\%) & 0.985 (0.976 to 0.992) & $-$0.001 ($-$0.003 to 0.000) & 789/11/0 & 799/0/1 \\
Expected-information disclosure & 778/800 (97.2\%) & 0.971 (0.958 to 0.983) & 0.715 (0.592 to 0.821) & 758/8/34 & 761/0/39 \\
Question-response alignment & 782/800 (97.8\%) & 0.977 (0.966 to 0.987) & 0.175 ($-$0.007 to 0.396) & 789/10/1 & 789/2/9 \\
Within-encounter consistency & 756/800 (94.5\%) & 0.943 (0.926 to 0.959) & 0.073 ($-$0.008 to 0.175) & 789/10/1 & 763/0/37 \\
No diagnostic or guidance leakage & 798/800 (99.8\%) & 0.997 (0.994 to 1.000) & 0.000 (0.000 to 0.000) & 798/2/0 & 800/0/0 \\
Behavioural-rule adherence & 755/800 (94.4\%) & 0.941 (0.924 to 0.957) & 0.297 (0.160 to 0.427) & 754/32/14 & 780/20/0 \\
Seven-dimension micro-level estimate & 5405/5600 (96.5\%) & 0.964 (0.957 to 0.971) & 0.462 (0.393 to 0.525) & 5399/88/113 & 5429/23/148 \\
\midrule
\multicolumn{6}{@{}l}{\textit{Reporter responses ($n=$160)}} \\
Case factual consistency & 150/160 (93.8\%) & 0.932 (0.888 to 0.972) & 0.614 (0.357 to 0.806) & 148/3/9 & 144/0/16 \\
No unsupported clinical content & 160/160 (100.0\%) & 1.000 (1.000 to 1.000) & Not estimable & 160/0/0 & 160/0/0 \\
Question-response alignment & 155/160 (96.9\%) & 0.968 (0.936 to 0.994) & 0.000 (0.000 to 0.000) & 155/5/0 & 160/0/0 \\
Within-encounter consistency & 156/160 (97.5\%) & 0.975 (0.949 to 0.994) & 0.000 (0.000 to 0.000) & 156/4/0 & 160/0/0 \\
Four-dimension micro-level estimate & 621/640 (97.0\%) & 0.969 (0.948 to 0.986) & 0.476 (0.265 to 0.684) & 619/12/9 & 624/0/16 \\
\bottomrule
\end{tabularx}
\begin{minipage}{\textwidth}
\footnotesize
P/F/NA denotes Pass, Fail, and not applicable. Confidence intervals used 10,000 response-level bootstrap samples. Percentage agreement and Gwet's AC1 were emphasised because ratings were concentrated in Pass.
\end{minipage}
\end{table}

\begin{table}[!htbp]
\centering
\caption{Joint fidelity rates for simulated-patient and reporter responses overall and by case, site, reporter role, and encounter stage.}
\label{tab:app-fid-rates}
\footnotesize
\begin{tabularx}{\textwidth}{@{} l *{3}{>{\centering\arraybackslash}X} @{}}
\toprule
Stratum & Patient responses with no clinical-fidelity failure & Patient responses with no failure on any of the seven dimensions & Reporter responses with no failure \\
\midrule
Overall & 773/800 (96.6\%) & 744/800 (93.0\%) & 155/160 (96.9\%) \\
Analytic-cohort overlap & 760/787 (96.6\%) & 731/787 (92.9\%) & 152/157 (96.8\%) \\
Case 1 & 100/100 (100.0\%) & 97/100 (97.0\%) & 20/20 (100.0\%) \\
Case 2 & 94/100 (94.0\%) & 93/100 (93.0\%) & 20/20 (100.0\%) \\
Case 3 & 99/100 (99.0\%) & 96/100 (96.0\%) & 19/20 (95.0\%) \\
Case 4 & 95/100 (95.0\%) & 92/100 (92.0\%) & 19/20 (95.0\%) \\
Case 5 & 98/100 (98.0\%) & 94/100 (94.0\%) & 19/20 (95.0\%) \\
Case 6 & 96/100 (96.0\%) & 91/100 (91.0\%) & 19/20 (95.0\%) \\
Case 7 & 95/100 (95.0\%) & 93/100 (93.0\%) & 19/20 (95.0\%) \\
Case 8 & 96/100 (96.0\%) & 88/100 (88.0\%) & 20/20 (100.0\%) \\
Site B & 389/400 (97.2\%) & 372/400 (93.0\%) & 77/80 (96.2\%) \\
Site S & 384/400 (96.0\%) & 372/400 (93.0\%) & 78/80 (97.5\%) \\
Diagnostic test reporter & n/a & n/a & 77/80 (96.2\%) \\
Physical examination reporter & n/a & n/a & 78/80 (97.5\%) \\
Early stage & 260/266 (97.7\%) & 244/266 (91.7\%) & 51/51 (100.0\%) \\
Middle stage & 259/267 (97.0\%) & 251/267 (94.0\%) & 47/50 (94.0\%) \\
Late stage & 254/267 (95.1\%) & 249/267 (93.3\%) & 57/59 (96.6\%) \\
\bottomrule
\end{tabularx}
\begin{minipage}{\textwidth}
\footnotesize
A response was counted only when neither rater identified a failure. Analytic-cohort overlap restricts the audit sample to responses from records in the final prediction cohort. Reporter-role strata apply only to reporter responses.
\end{minipage}
\end{table}

\begin{table}[!htbp]
\centering
\caption{Nested AUC and average precision for diagnostic non-success at minutes 60 and 120.}
\label{tab:app-auc-ap}
\small
\begin{tabular}{@{} l c c c c @{}}
\toprule
Case & Minute & Non-success proportion & AUC (95\% CI) & Non-success AP (95\% CI) \\
\midrule
1 & 60 & 0.708 & 0.732 (0.690 to 0.774) & 0.848 (0.808 to 0.885) \\
1 & 120 & 0.708 & 0.758 (0.717 to 0.796) & 0.863 (0.831 to 0.897) \\
2 & 60 & 0.797 & 0.775 (0.728 to 0.820) & 0.918 (0.892 to 0.943) \\
2 & 120 & 0.797 & 0.798 (0.752 to 0.842) & 0.925 (0.898 to 0.949) \\
3 & 60 & 0.703 & 0.713 (0.673 to 0.755) & 0.857 (0.826 to 0.888) \\
3 & 120 & 0.703 & 0.786 (0.747 to 0.821) & 0.897 (0.869 to 0.922) \\
4 & 60 & 0.804 & 0.777 (0.737 to 0.812) & 0.929 (0.904 to 0.951) \\
4 & 120 & 0.804 & 0.799 (0.761 to 0.836) & 0.942 (0.924 to 0.959) \\
5 & 60 & 0.526 & 0.857 (0.826 to 0.886) & 0.861 (0.825 to 0.896) \\
5 & 120 & 0.526 & 0.910 (0.888 to 0.933) & 0.897 (0.858 to 0.932) \\
6 & 60 & 0.306 & 0.783 (0.743 to 0.821) & 0.644 (0.575 to 0.719) \\
6 & 120 & 0.306 & 0.814 (0.778 to 0.848) & 0.677 (0.606 to 0.740) \\
7 & 60 & 0.837 & 0.665 (0.615 to 0.717) & 0.909 (0.879 to 0.935) \\
7 & 120 & 0.837 & 0.747 (0.687 to 0.795) & 0.934 (0.911 to 0.953) \\
8 & 60 & 0.620 & 0.693 (0.652 to 0.733) & 0.799 (0.760 to 0.837) \\
8 & 120 & 0.620 & 0.746 (0.708 to 0.783) & 0.833 (0.792 to 0.869) \\
\bottomrule
\end{tabular}
\begin{minipage}{\textwidth}
\footnotesize
AP treats diagnostic non-success as the positive class, and the non-success proportion is its expected value under random ranking. Confidence intervals used 1,000 student-level bootstrap samples of the saved outer-fold predictions.
\end{minipage}
\end{table}

\begin{table}[!htbp]
\centering
\caption{Minute-120 AUC of the selected multisource models and of trace activity alone.}
\label{tab:app-trace}
\small
\begin{tabular}{@{} l c c c @{}}
\toprule
Case & Multisource AUC & Trace-only AUC (95\% CI) & Difference \\
\midrule
1 & 0.754 & 0.606 (0.559--0.653) & 0.147 \\
2 & 0.832 & 0.590 (0.537--0.645) & 0.243 \\
3 & 0.788 & 0.707 (0.667--0.750) & 0.081 \\
4 & 0.826 & 0.688 (0.635--0.738) & 0.138 \\
5 & 0.920 & 0.680 (0.640--0.717) & 0.240 \\
6 & 0.832 & 0.733 (0.691--0.775) & 0.099 \\
7 & 0.809 & 0.583 (0.518--0.643) & 0.226 \\
8 & 0.670 & 0.677 (0.635--0.718) & $-$0.007 \\
\midrule
Mean & 0.804 & 0.658 & 0.146 \\
\bottomrule
\end{tabular}
\begin{minipage}{\textwidth}
\footnotesize
Development analyses. Trace-only predictors were restricted to source availability, event recency, and cumulative or interval activity counts.
\end{minipage}
\end{table}

\begin{table}[!htbp]
\centering
\caption{Removal of the MacBERT-derived indicators and performance of the indicators alone at minute 120.}
\label{tab:app-macbert}
\small
\begin{tabular}{@{} l c c c c @{}}
\toprule
Case & Full model AUC & AUC without the indicators & $\Delta$ & MacBERT-only AUC \\
\midrule
1 & 0.754 & 0.754 & $+$0.000 & 0.594 \\
2 & 0.832 & 0.832 & $+$0.000 & 0.591 \\
3 & 0.788 & 0.800 & $+$0.012 & 0.636 \\
4 & 0.826 & 0.826 & $+$0.000 & 0.716 \\
5 & 0.920 & 0.920 & $+$0.000 & 0.751 \\
6 & 0.832 & 0.832 & $+$0.000 & 0.723 \\
7 & 0.809 & 0.809 & $+$0.000 & 0.638 \\
8 & 0.670 & 0.683 & $+$0.013 & 0.633 \\
\midrule
Mean & 0.804 & 0.807 & $+$0.003 & 0.660 \\
\bottomrule
\end{tabular}
\begin{minipage}{\textwidth}
\footnotesize
Development analyses. Removing the indicators required retraining only for cases 3, 7, and 8, and the five text-only cases were unchanged. $\Delta$ is the AUC without the indicators minus the full-model AUC.
\end{minipage}
\end{table}

\begin{table}[!htbp]
\centering
\caption{Calibration of diagnostic non-success probabilities at minutes 60 and 120.}
\label{tab:app-calib}
\footnotesize
\setlength{\tabcolsep}{4pt}
\begin{tabular}{@{} l *{9}{c} @{}}
\toprule
 & & \multicolumn{4}{c}{Minute 60} & \multicolumn{4}{c}{Minute 120} \\
\cmidrule(lr){3-6} \cmidrule(lr){7-10}
Case & Non-success rate & Intercept & Slope & ECE & Brier & Intercept & Slope & ECE & Brier \\
\midrule
1 & 0.708 & 0.001 & 1.033 & 0.048 & 0.173 & 0.074 & 1.020 & 0.049 & 0.167 \\
2 & 0.797 & 0.075 & 1.012 & 0.037 & 0.127 & 0.189 & 0.899 & 0.041 & 0.122 \\
3 & 0.703 & 0.045 & 0.962 & 0.054 & 0.186 & 0.032 & 0.897 & 0.040 & 0.169 \\
4 & 0.804 & 0.214 & 0.891 & 0.046 & 0.141 & 0.293 & 0.870 & 0.050 & 0.131 \\
5 & 0.526 & $-$0.112 & 1.008 & 0.034 & 0.155 & 0.018 & 1.019 & 0.035 & 0.116 \\
6 & 0.306 & $-$0.135 & 0.978 & 0.051 & 0.160 & $-$0.099 & 0.931 & 0.041 & 0.153 \\
7 & 0.837 & $-$0.050 & 1.017 & 0.041 & 0.129 & 0.336 & 0.865 & 0.030 & 0.120 \\
8 & 0.620 & $-$0.028 & 1.004 & 0.077 & 0.211 & $-$0.026 & 1.024 & 0.056 & 0.197 \\
\bottomrule
\end{tabular}
\begin{minipage}{\textwidth}
\footnotesize
Probabilities were recalibrated within the outer training partitions. ECE used ten quantile bins.
\end{minipage}
\end{table}

\begin{table}[!htbp]
\centering
\caption{Selection of the highest-risk 20\% of students at minutes 60 and 120, with minute-60 PPV at review capacities of 10\% and 30\%.}
\label{tab:app-topk}
\footnotesize
\begin{tabularx}{\textwidth}{@{} l c >{\centering\arraybackslash}p{0.21\textwidth} *{3}{>{\centering\arraybackslash}X} >{\centering\arraybackslash}p{0.17\textwidth} >{\centering\arraybackslash}X @{}}
\toprule
Case & Non-success rate & PPV at minute 60 (95\% CI; lift) & Recall at minute 60 & PPV at 10\% capacity, minute 60 & PPV at 30\% capacity, minute 60 & PPV at minute 120 (95\% CI) & Recall at minute 120 \\
\midrule
1 & 0.708 & 0.844 (0.800--0.919; 1.19$\times$) & 0.238 & 0.940 & 0.847 & 0.919 (0.867--0.963) & 0.259 \\
2 & 0.797 & 0.957 (0.913--0.986; 1.20$\times$) & 0.240 & 0.957 & 0.952 & 0.957 (0.920--0.986) & 0.240 \\
3 & 0.703 & 0.895 (0.835--0.940; 1.27$\times$) & 0.253 & 0.910 & 0.846 & 0.925 (0.865--0.962) & 0.262 \\
4 & 0.804 & 0.956 (0.919--0.985; 1.19$\times$) & 0.238 & 0.926 & 0.931 & 0.978 (0.949--1.000) & 0.243 \\
5 & 0.526 & 0.880 (0.835--0.940; 1.67$\times$) & 0.335 & 0.955 & 0.854 & 0.940 (0.895--0.977) & 0.358 \\
6 & 0.306 & 0.592 (0.500--0.669; 1.94$\times$) & 0.387 & 0.646 & 0.549 & 0.577 (0.500--0.677) & 0.377 \\
7 & 0.837 & 0.938 (0.900--0.977; 1.12$\times$) & 0.224 & 0.938 & 0.933 & 0.931 (0.892--0.969) & 0.222 \\
8 & 0.620 & 0.818 (0.750--0.886; 1.32$\times$) & 0.265 & 0.862 & 0.823 & 0.886 (0.826--0.939) & 0.287 \\
\bottomrule
\end{tabularx}
\begin{minipage}{\textwidth}
\footnotesize
Students were ranked separately within each teaching site before aggregation. Unless a capacity is given, columns refer to the highest-risk 20\%. Confidence intervals used 1,000 student-level bootstrap samples within site.
\end{minipage}
\end{table}

\begin{table}[!htbp]
\centering
\caption{Outcome-class counts and support level for the cross-site analysis.}
\label{tab:app-support}
\small
\begin{tabular}{@{} l c c c @{}}
\toprule
Case & Site B, non-success / success $n$ & Site S, non-success / success $n$ & Support \\
\midrule
1 & 132 / 62 & 346 / 135 & adequate ($\geq$50) \\
2 & 161 / 50 & 389 / 90 & adequate ($\geq$50) \\
3 & 164 / 28 & 306 / 171 & limited (20--49) \\
4 & 185 / 19 & 362 / 114 & sparse ($<$20) \\
5 & 124 / 65 & 225 / 250 & adequate ($\geq$50) \\
6 & 97 / 77 & 102 / 375 & adequate ($\geq$50) \\
7 & 149 / 28 & 396 / 78 & limited (20--49) \\
8 & 137 / 48 & 271 / 202 & limited (20--49) \\
\bottomrule
\end{tabular}
\begin{minipage}{\textwidth}
\footnotesize
Support levels follow the smaller minority-class count across the two sites.
\end{minipage}
\end{table}

\begin{table}[!htbp]
\centering
\caption{Pooled and bidirectional cross-site AUC at minute 60.}
\label{tab:app-loso60}
\small
\begin{tabular}{@{} l c c c @{}}
\toprule
Case & Pooled AUC & Train S $\to$ test B, AUC (95\% CI) & Train B $\to$ test S, AUC (95\% CI) \\
\midrule
1 & 0.732 & 0.801 (0.730--0.869) & 0.659 (0.602--0.710) \\
2 & 0.775 & 0.853 (0.780--0.907) & 0.687 (0.622--0.745) \\
3 & 0.713 & 0.745 (0.630--0.859) & 0.628 (0.578--0.674) \\
4 & 0.777 & 0.884 (0.767--0.962) & 0.650 (0.593--0.709) \\
5 & 0.857 & 0.864 (0.805--0.921) & 0.748 (0.702--0.790) \\
6 & 0.783 & 0.768 (0.696--0.832) & 0.723 (0.661--0.777) \\
7 & 0.665 & 0.741 (0.644--0.823) & 0.639 (0.567--0.698) \\
8 & 0.693 & 0.704 (0.614--0.789) & 0.643 (0.591--0.689) \\
\midrule
Mean & 0.749 & 0.795 & 0.672 \\
\bottomrule
\end{tabular}
\begin{minipage}{\textwidth}
\footnotesize
Pooled AUC is the minute-60 nested cross-validation estimate. Confidence intervals used 500 student-level bootstrap samples.
\end{minipage}
\end{table}

\begin{table}[!htbp]
\centering
\caption{Cross-site discrimination, calibration, and selection of the highest-risk 20\% summarised by target site.}
\label{tab:app-heldout}
\small
\begin{tabular}{@{} c c c c c c c @{}}
\toprule
Minute & Target site & Mean AUC & Raw ECE & Recalibrated ECE & Highest-risk 20\% PPV & Lift \\
\midrule
60 & B & 0.795 & 0.102 & 0.061 & 0.923 & 1.25 \\
60 & S & 0.672 & 0.190 & 0.044 & 0.804 & 1.40 \\
120 & B & 0.831 & 0.087 & 0.056 & 0.937 & 1.27 \\
120 & S & 0.733 & 0.097 & 0.051 & 0.840 & 1.45 \\
\bottomrule
\end{tabular}
\begin{minipage}{\textwidth}
\footnotesize
Mean AUC, PPV, and lift summarise all eight cases. ECE values average the case-direction combinations whose transferred scores had a probability scale, which were all eight for each target site except six at minute 60 with site S as the target. Recalibrated ECE used cross-fitted target-site outcomes.
\end{minipage}
\end{table}

\begin{table}[!htbp]
\centering
\caption{Target-site recalibration by number of target-site outcomes.}
\label{tab:app-learning}
\footnotesize
\begin{tabular}{@{} c c c c c c c c @{}}
\toprule
Minute & Calibration $n$ & Raw ECE & Recalibrated ECE & ECE improved & Raw Brier & Recalibrated Brier & Brier improved \\
\midrule
60 & 25 & 0.142 & 0.107 & 7/14 & 0.178 & 0.166 & 6/14 \\
60 & 50 & 0.146 & 0.092 & 8/14 & 0.178 & 0.158 & 7/14 \\
60 & 100 & 0.155 & 0.091 & 10/14 & 0.179 & 0.154 & 10/14 \\
120 & 25 & 0.094 & 0.107 & 3/16 & 0.154 & 0.161 & 3/16 \\
120 & 50 & 0.097 & 0.091 & 8/16 & 0.154 & 0.153 & 8/16 \\
120 & 100 & 0.106 & 0.088 & 11/16 & 0.154 & 0.149 & 11/16 \\
\bottomrule
\end{tabular}
\begin{minipage}{\textwidth}
\footnotesize
Recalibration was fitted on 25, 50, or 100 target-site outcomes and evaluated on the remaining target-site records. Entries average case-direction means across 200 repeats. The improved columns give the number of case-direction combinations in which the metric improved.
\end{minipage}
\end{table}

\begin{table}[!htbp]
\centering
\caption{Minute-60 baseline using pre-task measures and teaching site, compared with the nested process model.}
\label{tab:app-context}
\small
\begin{tabular}{@{} l c c c @{}}
\toprule
Case & Pre-task and site AUC (95\% CI) & Increase with process record (95\% CI) & Process model AUC \\
\midrule
1 & 0.527 (0.479 to 0.572) & $+$0.206 ($+$0.145 to $+$0.275) & 0.732 \\
2 & 0.572 (0.519 to 0.629) & $+$0.203 ($+$0.139 to $+$0.267) & 0.775 \\
3 & 0.627 (0.583 to 0.670) & $+$0.086 ($+$0.035 to $+$0.136) & 0.713 \\
4 & 0.636 (0.584 to 0.688) & $+$0.140 ($+$0.086 to $+$0.194) & 0.777 \\
5 & 0.615 (0.572 to 0.656) & $+$0.242 ($+$0.196 to $+$0.288) & 0.857 \\
6 & 0.701 (0.656 to 0.749) & $+$0.082 ($+$0.034 to $+$0.131) & 0.783 \\
7 & 0.510 (0.452 to 0.567) & $+$0.154 ($+$0.073 to $+$0.235) & 0.665 \\
8 & 0.616 (0.572 to 0.661) & $+$0.077 ($+$0.026 to $+$0.127) & 0.693 \\
\bottomrule
\end{tabular}
\begin{minipage}{\textwidth}
\footnotesize
The baseline was evaluated on the outer folds of the primary model. Intervals used 1,000 paired student-level bootstrap samples.
\end{minipage}
\end{table}

\begin{table}[!htbp]
\centering
\caption{Nested validation in two minute-60 subsets intended to represent ongoing encounters.}
\label{tab:app-subsets}
\small
\begin{tabularx}{\textwidth}{@{} l *{5}{>{\centering\arraybackslash}X} @{}}
\toprule
Case & Records with usable diagnosis timing & No main diagnosis yet, $n$ & No main diagnosis yet, AUC (95\% CI) & Activity in minutes 45--60, $n$ & Activity in minutes 45--60, AUC (95\% CI) \\
\midrule
1 & 602 & 379 & 0.739 (0.687--0.793) & 565 & 0.702 (0.654--0.750) \\
2 & 638 & 300 & 0.636 (0.557--0.707) & 467 & 0.733 (0.673--0.787) \\
3 & 602 & 358 & 0.584 (0.522--0.645) & 528 & 0.656 (0.607--0.702) \\
4 & 639 & 302 & 0.645 (0.579--0.708) & 486 & 0.747 (0.699--0.794) \\
5 & 606 & 311 & 0.769 (0.717--0.816) & 507 & 0.832 (0.797--0.866) \\
6 & 602 & 304 & 0.671 (0.589--0.751) & 471 & 0.730 (0.677--0.782) \\
7 & 615 & 296 & 0.646 (0.574--0.720) & 467 & 0.657 (0.590--0.719) \\
8 & 630 & 227 & 0.628 (0.549--0.696) & 418 & 0.536 (0.482--0.594) \\
\midrule
Mean & & & 0.665 & & 0.699 \\
\bottomrule
\end{tabularx}
\begin{minipage}{\textwidth}
\footnotesize
Models were refitted and selected within each subset.
\end{minipage}
\end{table}

\begin{table}[!htbp]
\centering
\caption{Nested AUC under the any-credit endpoint ($D>0$) and the primary endpoint ($D=2$).}
\label{tab:app-anycredit}
\small
\begin{tabular}{@{} l c c c c @{}}
\toprule
Case & Any credit, minute 60 & Primary endpoint, minute 60 & Any credit, minute 120 & Primary endpoint, minute 120 \\
\midrule
1 & 0.757 & 0.732 & 0.762 & 0.758 \\
2 & 0.787 & 0.775 & 0.828 & 0.798 \\
3 & 0.710 & 0.713 & 0.766 & 0.786 \\
4 & 0.744 & 0.777 & 0.784 & 0.799 \\
5 & 0.852 & 0.857 & 0.922 & 0.910 \\
6 & 0.797 & 0.783 & 0.818 & 0.814 \\
7 & 0.704 & 0.665 & 0.764 & 0.747 \\
8 & 0.803 & 0.693 & 0.846 & 0.746 \\
\midrule
Mean & 0.769 & 0.749 & 0.811 & 0.795 \\
\bottomrule
\end{tabular}
\begin{minipage}{\textwidth}
\footnotesize
The any-credit endpoint counts D-scores of 1 and 2 as diagnostic success.
\end{minipage}
\end{table}

\begin{table}[!htbp]
\centering
\caption{Nested AUC with and without site information.}
\label{tab:app-nosite}
\small
\begin{tabular}{@{} l c c c c c c @{}}
\toprule
 & \multicolumn{3}{c}{Minute 60} & \multicolumn{3}{c}{Minute 120} \\
\cmidrule(lr){2-4} \cmidrule(lr){5-7}
Case & With site & Without site & $\Delta$ & With site & Without site & $\Delta$ \\
\midrule
1 & 0.732 & 0.733 & $+$0.001 & 0.758 & 0.719 & $-$0.039 \\
2 & 0.775 & 0.759 & $-$0.015 & 0.798 & 0.785 & $-$0.013 \\
3 & 0.713 & 0.713 & $+$0.000 & 0.786 & 0.783 & $-$0.002 \\
4 & 0.777 & 0.777 & $+$0.001 & 0.799 & 0.804 & $+$0.004 \\
5 & 0.857 & 0.852 & $-$0.005 & 0.910 & 0.908 & $-$0.002 \\
6 & 0.783 & 0.782 & $-$0.001 & 0.814 & 0.808 & $-$0.006 \\
7 & 0.665 & 0.668 & $+$0.004 & 0.747 & 0.749 & $+$0.001 \\
8 & 0.693 & 0.694 & $+$0.000 & 0.746 & 0.737 & $-$0.009 \\
\midrule
Mean & 0.749 & 0.747 & & 0.795 & 0.787 & \\
\bottomrule
\end{tabular}
\begin{minipage}{\textwidth}
\footnotesize
$\Delta$ is the AUC without site information minus the AUC with site information.
\end{minipage}
\end{table}

\begin{table}[!htbp]
\centering
\caption{AUC after removal of reflection text in cases 4--6.}
\label{tab:app-reflection}
\small
\begin{tabular}{@{} l c c c c c c @{}}
\toprule
 & \multicolumn{3}{c}{Minute 60} & \multicolumn{3}{c}{Minute 120} \\
\cmidrule(lr){2-4} \cmidrule(lr){5-7}
Case & Full & No reflection & $\Delta$ & Full & No reflection & $\Delta$ \\
\midrule
4 & 0.789 & 0.788 & $-$0.002 & 0.826 & 0.817 & $-$0.009 \\
5 & 0.869 & 0.858 & $-$0.011 & 0.920 & 0.911 & $-$0.009 \\
6 & 0.808 & 0.791 & $-$0.017 & 0.832 & 0.814 & $-$0.018 \\
\bottomrule
\end{tabular}
\begin{minipage}{\textwidth}
\footnotesize
Development analyses. $\Delta$ is the AUC without reflection text minus the full-model AUC.
\end{minipage}
\end{table}

\begin{table}[!htbp]
\centering
\caption{Mean AUC across the eight cases by exposure sequence.}
\label{tab:app-sequence}
\small
\begin{tabular}{@{} l c c c @{}}
\toprule
Sequence & Records & Mean AUC at minute 60 (range across cases) & Mean AUC at minute 120 (range across cases) \\
\midrule
CN & 834 & 0.682 (0.581--0.800) & 0.714 (0.620--0.860) \\
AI & 872 & 0.745 (0.678--0.813) & 0.765 (0.693--0.839) \\
SF & 931 & 0.772 (0.645--0.843) & 0.786 (0.653--0.901) \\
SF-AI & 916 & 0.717 (0.565--0.873) & 0.740 (0.606--0.904) \\
AI-SF & 887 & 0.718 (0.647--0.847) & 0.772 (0.699--0.878) \\
SF+AI & 898 & 0.732 (0.651--0.820) & 0.741 (0.600--0.852) \\
\bottomrule
\end{tabular}
\begin{minipage}{\textwidth}
\footnotesize
The development pipeline was rerun within each exposure sequence, and the estimates are descriptive. CN denotes the control sequence, AI chatbot support, and SF scaffolding.
\end{minipage}
\end{table}


\bio{}
\endbio

\bio{}
\endbio

\end{document}